\documentclass[twocolumn]{aastex701}
\usepackage{xspace}
\usepackage{amsmath}
\usepackage{xcolor}

\newcommand{\units}[1]{\ensuremath{\mathrm{{#1}}}}

\newcommand{\Mbh}{\ensuremath{M_{\bullet}}\xspace}
\newcommand{\kms}{\units{km\,s^{-1}}\xspace}
\newcommand{\Msun}{\units{M_{\scriptstyle{\odot}}}\xspace}

\newcommand{\kpc}{\units{kpc}\xspace}

\newcommand{\simsym}{\mathord{\sim}}

\begin{document}

\submitjournal{ApJ}

\title{Schwarzschild Orbit-library Modeling with an Order of Magnitude Fewer Models: Adaptive Gaussian-process Sampling}

\correspondingauthor{Thomas K. Waters}

\author[orcid=0000-0002-5231-7240]{Thomas K. Waters}
\affiliation{Department of Astronomy, University of Michigan, 1085 S. University Avenue, Ann Arbor, MI 48109, USA}
\email{waterstk@umich.edu}

\author[orcid=0000-0002-1146-0198]{Kayhan Gültekin}
\affiliation{Department of Astronomy, University of Michigan, 1085 S. University Avenue, Ann Arbor, MI 48109, USA}
\email{kayhan@umich.edu}

\shorttitle{SAGARI: Adaptive Sampling for Schwarzschild Modeling}
\shortauthors{Waters \& G\"ultekin}

\begin{abstract}
Schwarzschild orbit-superposition modeling is the most general stellar-dynamical method for measuring supermassive black hole masses, but it is computationally expensive. Each model traditionally takes hours of CPU time, and nested grids often require $\gtrsim10^4$ models to constrain black hole masses. To reduce this cost, we developed an adaptive sampling method, SAGARI (Schwarzschild Adaptive Gaussian-process Acquisition, Refinement, and Inference), that replaces the nested grid. Although designed for Schwarzschild modeling, SAGARI needs only the parameters and $\chi^2$ of each model and can therefore be used with any modeling code. SAGARI draws an initial space-filling sample from a scrambled Sobol sequence, then fits a Gaussian-process surrogate that separates the smooth $\chi^2$ surface from the scatter between models. It places most new models where the Expected Improvement is highest, while continuing the Sobol sequence to search for unresolved features. This process repeats until smoothed parameter ranges stop changing. We validate SAGARI on a synthetic two-basin benchmark, where it finds a narrow, deeper minimum far more often than a nested grid and locates it two to four times more accurately than simpler searches. We also repeat two published stellar-dynamical black hole mass measurements with SAGARI, NGC~5102 and NGC~3258, computing every model anew. It recovers the published black hole mass of NGC~5102 with $36$ times fewer models than the original grid-based analysis and of NGC~3258 with $12$ times fewer. SAGARI is released as an open-source Python package.
\end{abstract}


\section{Introduction} \label{sec:intro}

    A supermassive black hole (SMBH) can be weighed directly by measuring its dynamical influence on the stars or gas around it, but this is possible for only a limited, mostly nearby sample of galaxies \citep[e.g.,][]{Macchetto1997, Peterson2004, Gebhardt2011}. Larger samples rely on scaling relations between SMBH mass and host-galaxy properties such as stellar velocity dispersion, bulge mass, and luminosity \citep[e.g.,][]{Ferrarese2000, Gebhardt2000, Kormendy&Ho2013}. Because these relations are calibrated on the direct measurements, systematic or statistical errors in that calibration sample propagate into every mass inferred from them \citep[e.g.,][]{Bentz2010, Gultekin2019}. Growing the sample of direct measurements and understanding the systematics of each measurement method therefore remain independently valuable.

    Of the direct methods, stellar dynamics applies to the widest range of galaxies, since it needs neither an active nucleus nor a disk of cold gas or masers \citep{vanderMarel1998, Gebhardt2000}. Schwarzschild orbit-superposition modeling \citep{Schwarzschild1979} is the most flexible stellar-dynamical method, making no assumption about the shape of the stellar distribution function. It has produced a large share of the SMBH masses measured in nearby early-type galaxies \citep[e.g.,][and the compilations of \citealp{Kormendy&Ho2013, Saglia2016}]{vanderMarel1998, Cretton1999, Gebhardt2003, Siopis2009}. Jeans anisotropic models \citep[JAM;][]{Cappellari2008, Cappellari2020}, by comparison, fit only the first two moments of the stellar velocity distribution, assume the shape and orientation of the velocity ellipsoid, and take only seconds to compute. Schwarzschild modeling tests a trial gravitational potential by integrating a library of stellar orbits and asking whether a non-negative combination of those orbits can reproduce the observed light distribution and line-of-sight velocity distributions (LOSVDs), without these assumptions.

    This flexibility makes Schwarzschild modeling computationally expensive. Evaluating one trial potential requires deprojecting the light, integrating $\simsym10^4$ orbits, convolving the projected LOSVD of each orbit with the instrumental point-spread function (PSF), and solving a regularized, constrained optimization for the orbital weights, together traditionally taking hours of CPU time. As is common in orbit-superposition modeling, we call one such evaluation of a trial potential a ``model'', which differs from the meaning of the word in Bayesian inference. A model returns only its $\chi^2$ at one point in parameter space, with no information about how $\chi^2$ changes nearby, and $\chi^2$ in fact varies irregularly between nearby models (Section~\ref{sec:chi2_scatter}). Gradient-based optimizers and samplers applied directly to these model evaluations are therefore not practical. The parameters of each new model must be chosen from the $\chi^2$ values of models already computed.

    Most published analyses choose these models with a coarse grid followed by one or more finer grids centered on the $\chi^2$ minimum \citep[e.g.,][]{Gebhardt2003, Gultekin2009a, Gebhardt&Thomas2009, Shen&Gebhardt2010, Rusli2013, Gultekin2024, Waters2024, Waters2026}. A grid of $n$ values per parameter in $d$ parameters requires $n^d$ models, limiting practical searches to four or five free parameters and making it expensive to add, e.g., a dark halo, a radial gradient in the stellar mass-to-light ratio, or a free inclination. The published analysis of NGC~5102 \citep{Waters2026}, for example, evaluated $3.2\times10^4$ models for only four parameters, and much of this is wasteful, since many grid points lie far from the minimum and contribute almost nothing to the final constraints.

    Other groups have reduced this cost by searching with fewer models or by making each model faster to compute. DYNAMITE evaluates models one step from the current best fit along each parameter axis, shrinking the step when an iteration fails to improve the fit \citep{Thater2022, Thater2026}. The \textsc{TriOS} group fits a Gaussian-process (GP) regression to batches of models drawn from Latin-hypercube designs and draws later batches from the region the fitted surface allows \citep{Liepold2020, Pilawa2022, Quenneville2022, Liepold2023_M87MBH, Pilawa2024}. The Munich \textsc{smart} code searches with a derivative-free optimizer under a penalized model-selection statistic \citep{Lipka&Thomas2021, Neureiter2021, Thomas&Lipka2022, deNicola2024}. A GPU implementation cuts the time of one model to $\simsym1$\,s, which makes direct Markov chain Monte Carlo sampling feasible even in a high-dimensional parameter space \citep{Zhang2026}. None of these published methods explicitly models the irregular, model-to-model variation in $\chi^2$ noted above when choosing which models to evaluate next, although \citet{Neureiter2023} report jagged $\chi^2$ curves across neighboring mass models and \citet{Zhang2026} rescale their likelihood empirically after finding that $\chi^2$ changes by $\simsym10$ between nearly identical potentials. Left unmodeled, this variation can be mistaken for real structure by a smooth interpolant, or can lead a search that follows the single lowest-$\chi^2$ model to settle on a model that has low $\chi^2$ only by chance.

    We present an adaptive search built around this scatter and release it as the publicly available Python package SAGARI (Schwarzschild Adaptive Gaussian-process Acquisition, Refinement, and Inference).\footnote{\url{https://github.com/thomas-k-waters/sagari}. All versions are archived at \dataset[doi:10.5281/zenodo.23386326]{https://doi.org/10.5281/zenodo.23386326} \citep{sagari}. Changes to default settings are listed in the package documentation.} Because SAGARI needs only the parameters and $\chi^2$ of each model, it can drive any modeling code that returns one. It draws an initial space-filling design, fits a GP surrogate that separates the smooth trend in $\chi^2$ from the model-to-model scatter, and uses this surrogate to concentrate new models where they are most informative while continuing to explore the full parameter space, stopping once smoothed parameter ranges stop changing. We describe the method in full in Section~\ref{sec:sampling}.

    We validate SAGARI first on a synthetic benchmark (Section~\ref{sec:sampling_validation}), then by repeating two published stellar-dynamical black hole mass measurements with SAGARI, NGC~5102 \citep{Waters2026} and NGC~3258 \citep{Waters2024}, computing every model anew with the current implementation of the orbit code. It recovers the published black hole mass of NGC~5102 with $36$ times fewer models than the original grid-based analysis, and of NGC~3258 with $12$ times fewer models. SAGARI drives the axisymmetric, three-integral orbit-superposition code of \citet{Gebhardt2003} and \citet{Siopis2009} throughout, and it has since been used to measure new black hole masses in papers in preparation.

    This paper is organized as follows. Section~\ref{sec:sco_modeling} summarizes the orbit-superposition models and the scatter in their $\chi^2$. Section~\ref{sec:sampling} presents the adaptive search, and Section~\ref{sec:sampling_validation} validates it on a synthetic benchmark and two published analyses. Section~\ref{sec:discussion} discusses where the savings of the method come from, how it relates to other ways of reducing the cost of a measurement, and how it could be improved. We summarize in Section~\ref{sec:summary}.

\section{Orbit-superposition Models} \label{sec:sco_modeling}

    In this work, we use axisymmetric, three-integral Schwarzschild orbit-superposition models \citep{Schwarzschild1979}. Our implementation follows the methodology of \citet{Gebhardt2000, Gebhardt2003} and \citet{Siopis2009} and is the same framework used in several recent stellar-dynamical SMBH measurements \citep[e.g.,][]{Gultekin2024, Waters2024, Lujan2025, Waters2026}. In this section, we describe the steps needed to evaluate a single trial potential and the computational cost of each step. These costs limit the number of models a measurement can afford, and they motivate the adaptive search in Section~\ref{sec:sampling}. We then describe the scatter in the $\chi^2$ returned by the fit, which shapes how that search must treat each model.

\subsection{Mass Model and Free Parameters} \label{sec:massmodel}

    Our mass model is composed of a stellar component, a dark matter halo component, and a central point mass. To determine the stellar component, we first deproject the observed surface-brightness distribution assuming axisymmetry and an inclination $i$, with $i=90^\circ$ an edge-on view. This gives an intrinsic luminosity density $\nu(r,\theta)$ in spherical polar coordinates, with $r$ the spherical radius and $\theta$ the polar angle from the symmetry axis. The stellar mass density is then
\begin{equation}
    \rho_\ast(r,\theta) = \Upsilon(r,\theta)\,\nu(r,\theta),
\end{equation}
    where $\Upsilon$ is the stellar mass-to-light ratio, which we take to be spatially constant unless stated otherwise. We compute the stellar potential by solving Poisson's equation. To determine the gravitational potential, we add the central point mass $\Mbh$ and the dark matter halo components. We parameterize the dark matter halo with a spherical, cored logarithmic model \citep{Binney&Tremaine2008}, with potential and density
\begin{equation}
    \Phi_h(r) = \tfrac{1}{2}v_c^2\ln\!\left(r_c^2+r^2\right),
    \label{eq:halopot}
\end{equation}
\begin{equation}
    \rho_h(r) = \frac{v_c^2}{4\pi G}\,\frac{3r_c^2+r^2}{\left(r_c^2+r^2\right)^2},
    \label{eq:halorho}
\end{equation}
    where $r$ is the spherical radius, $G$ is the gravitational constant, $v_c$ is the asymptotic circular velocity, and $r_c$ is the core radius. In the general axisymmetric model, a trial potential is therefore described by a set of parameters
\begin{equation}
    \boldsymbol{\theta} = (\Mbh,\ \Upsilon,\ v_c,\ r_c,\ i).
    \label{eq:theta}
\end{equation}
    In practice, some of these parameters may be fixed by independent constraints, and some galaxies require additional parameters. For example, the variable mass-to-light ratio model of \citet{Waters2026} adds $\xi$, the ratio of the mass-to-light ratios of the nuclear star cluster and the bulge. Each free parameter adds a dimension to the space that must be searched, and each point in that space is a separate potential that requires its own orbit library and weight solve (Section~\ref{sec:weights}).

\subsection{Orbit Libraries and the Orbital Weights} \label{sec:weights}

    In an axisymmetric potential, every orbit conserves its energy $E$ and the component of its angular momentum along the symmetry axis, $L_z$. Most orbits in such potentials are regular, meaning they also conserve a third integral of motion, $I_3$. This integral has no general analytic form and controls the shape of the orbit in the meridional plane, such as how far the orbit rises above the equatorial plane \citep{Binney&Tremaine2008}. For each trial potential, or model (Section~\ref{sec:intro}), we integrate a library of $\simsym10^4$ orbits that samples the available phase space in $E$, $L_z$, and $I_3$ \citep{Gebhardt2003, Thomas2004, Siopis2009}. Because $I_3$ cannot be written down directly, the code samples it numerically, by launching orbits with the same $E$ and $L_z$ from different starting points in the meridional plane. For each orbit, we record the time it spends in each spatial cell of the model and its contribution to the LOSVD of each kinematic aperture. The model observables are then projected along the line of sight, convolved with the PSF of the data, and binned in the same way as the data. Integrating the library and convolving it with the PSF takes minutes of CPU time.

    For a fixed potential, the free quantities are the non-negative orbital weights $w_k$. Following \citet{Richstone&Tremaine1988} and \citet{Gebhardt2003}, we find them by maximizing
\begin{equation}
    \hat{S} = S - \alpha\,\chi^2,
    \qquad
    S = -\sum_k w_k \ln\frac{w_k}{V_k},
    \label{eq:profit}
\end{equation}
    subject to the condition that the weighted orbits reproduce the model luminosity density in every spatial cell. Here, $V_k$ is the phase-space volume of orbit $k$, the entropy $S$ favors a smooth distribution function, and $\alpha\ge0$ sets the balance between fitting the kinematics and keeping the distribution function smooth. The $\chi^2$ compares the model and observed LOSVDs,
\begin{equation}
    \chi^2 = \sum_{j}\sum_{m}
    \frac{\left(f_j D_{jm} - \sum_k w_k L_{jmk}\right)^2}{\left(f_j\,\epsilon_{jm}\right)^2},
    \label{eq:chi2}
\end{equation}
    where $j$ runs over the kinematic apertures and $m$ over the model velocity bins. $D_{jm}$ and $\epsilon_{jm}$ are the observed LOSVD and its uncertainty, resampled onto the model velocity bins. $L_{jmk}$ is the PSF-convolved contribution of orbit $k$, and $f_j$ is the fraction of the model light in aperture $j$ that falls inside the velocity range covered by the data. The light distribution enters only through the constraints on the weights and does not contribute to $\chi^2$. Because each observed LOSVD is resampled onto the correlated velocity bins of the model, we do not interpret the absolute value of $\chi^2$ using the nominal number of degrees of freedom. Inferences from the fitted surface use differences $\Delta\chi^2$ (Section~\ref{sec:posterior}).

    The value of $\chi^2$ returned for a potential therefore depends on the choice of $\alpha$ in Equation~(\ref{eq:profit}). A small $\alpha$ gives a smooth distribution function that may fit the LOSVDs poorly, while a large $\alpha$ fits the LOSVDs more closely at the expense of smoothness. We follow \citet{Gebhardt2003} and increase $\alpha$ in a fixed sequence of steps from pure maximum entropy ($\alpha=0$) toward progressively larger values, with each step starting from the weights of the previous one. The sequence ends when $\chi^2$ changes by less than $0.02$ between steps, and we report the final $\chi^2$ as an approximation to the lowest value the library can reach while reproducing the light. In potentials where the library cannot reproduce the light, the sequence stops early and the model returns a large $\chi^2$ or fails. Such models lie far from the minimum.

    The weight solve is the most expensive step of a model. Each step of the $\alpha$ sequence is a separate constrained optimization over the $\simsym10^4$ orbital weights, and the full sequence can take ten times as long as integrating and convolving the library. In the original implementation, a single model therefore takes hours of CPU time. An optimized implementation of the weight solve and the orbit-library integration, using BLAS/LAPACK linear-algebra routines in place of the original hand-written loops and a lookup table for the orbit integration, reduces this cost without changing the result. In a test of 15 models spanning the full parameter space of NGC~4751, the mean time per model fell from 9072 s to 679 s, about 13 times faster. The largest relative change in the final $\chi^2$ was $2\times10^{-7}$, and the orbit libraries were byte-identical. Finding the minimum and mapping the uncertainties around it still takes many models. Recent analyses with nested grids used $9130$ models for NGC~3258 \citep{Waters2024} and $3.2\times10^4$ for NGC~5102 \citep{Waters2026}. Both predate the optimized implementation. The cost of a measurement is set by the number of models it needs, and Section~\ref{sec:sampling} describes how we choose them.

\subsection{Scatter in the Recovered \texorpdfstring{$\chi^2$}{chi2}} \label{sec:chi2_scatter}

    Cost is not the only property of the models that affects the search. As noted in Section~\ref{sec:intro}, two models with nearly identical potentials can return noticeably different values of $\chi^2$. This scatter has several sources. Because the orbit library is finite and its initial conditions lie on a discrete grid, a small change in the potential can add or remove whole sequences of orbits. The weight solve is iterative and stops at a finite tolerance, and the sequence of $\alpha$ values can end at a different step for neighboring models. In addition, the code projects each time step of an orbit onto the sky at a single azimuth drawn from a pseudo-random sequence. Because this sequence starts from a fixed seed, a model rerun with identical inputs returns an identical $\chi^2$. Any change to the potential, however, changes the orbits and the azimuths drawn for them. The azimuthal projections of neighboring models therefore behave approximately as independent draws, and their residuals can retain some short-range correlation.

    Evaluating more points in parameter space does not remove these effects from the individual model evaluations. We model them together as random scatter, with standard deviation $\sigma_{\chi^2}$, about a smooth underlying $\chi^2$ surface, and we write $\hat{\sigma}_{\chi^2}$ for its estimate from the models themselves (Section~\ref{sec:gp}). Because the magnitude of the scatter can be comparable to the differences in $\chi^2$ between local minima of the surface, two competing solutions are not reliably distinguished by their $\chi^2$ alone.

    This scatter has three consequences for the parameter search. First, the single lowest-$\chi^2$ model is a poor estimate of the best-fit parameters, since an isolated low model may be low only because of scatter. Second, a smooth function fitted to the raw $\chi^2$ values can mistake the scatter for real structure unless the fit includes an explicit term for it. Third, parameter intervals should be derived from the smooth underlying surface rather than directly from the scattered model values. We address the first two in Sections~\ref{sec:gp}--\ref{sec:convergence} and the third in Section~\ref{sec:posterior}.

\section{Adaptive Sampling of the Parameter Space} \label{sec:sampling}
\begin{figure}[tb!]
    \centering
    \includegraphics[width=\columnwidth]{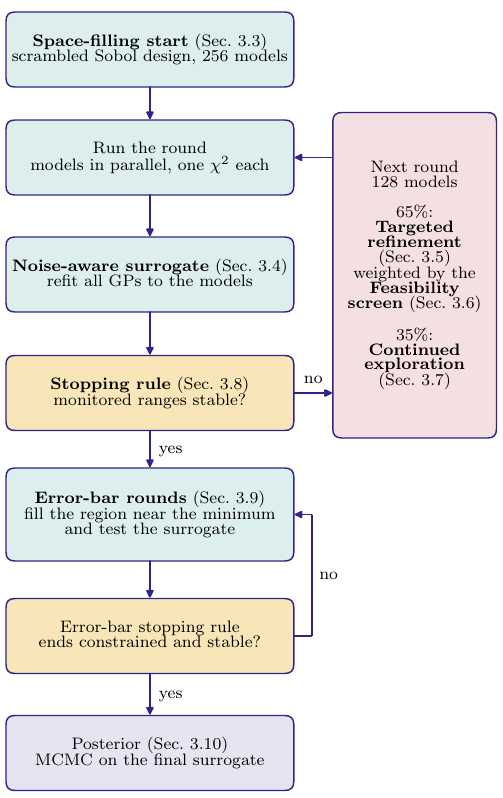}
    \caption{Flowchart of a SAGARI run. The bold labels name the seven ingredients listed in Section~\ref{sec:sampling}. The round size of $128$ and the exploration share of $35\%$ are the default values in the published package and are adopted in this work. After the space-filling start, the models of each round are computed. The main and monitoring surrogates are refitted to the models inside their training windows, the feasibility GP to all of them, and the stopping rule is checked. Until the monitored ranges are stable, each new round combines refinement models chosen by Expected Improvement, weighted by the feasibility screen, with continued Sobol exploration. After the search stops, error-bar rounds fill the region near the minimum and test the surrogate, repeating until the uncertainty of the surrogate at the ends of the intervals is small and stable, or until further sampling is judged unlikely to change the intervals appreciably. The posterior is then sampled from the final surrogate. The search locates and maps the minimum, and the error-bar rounds sharpen the region used to derive the final parameter intervals.}
    \label{fig:flowchart}
\end{figure}

    In this section, we describe our Python-based adaptive sampling method, SAGARI. It chooses models in a sequence of ``rounds'', each of which is a batch of models that are chosen together and then computed in parallel. SAGARI is a sequential design, which chooses each round using every model evaluated before it and lets a stopping rule set the number of rounds. Sequential designs of this kind are the standard approach of Bayesian optimization for expensive functions \citep{Kushner1964, Mockus1975, Jones1998, Shahriari2016}. We call one application of SAGARI to a galaxy, from its first round of models to the posterior, a ``run''. A run has two phases. The search (ingredients 1--6 below) finds the global $\chi^2$ minimum and maps the region around it. The error-bar rounds (ingredient 7) then add models that sharpen the uncertainties of the parameters. Each run combines the following seven ingredients:
\begin{enumerate}
    \item \textit{Space-filling start} (Section~\ref{sec:sobol}). The first round of models is spread efficiently over the whole parameter space using a scrambled Sobol sequence.
    \item \textit{Noise-aware surrogate} (Section~\ref{sec:gp}). A Gaussian-process (GP) surrogate is fit to the $\chi^2$ surface, creating a smooth, inexpensive approximation of $\chi^2$ across the parameter space that accounts for the scatter between models.
    \item \textit{Targeted refinement} (Section~\ref{sec:gpei}). Each later round places most of its models where the surrogate predicts the largest Expected Improvement in $\chi^2$, which favors regions where the predicted $\chi^2$ is low or where the uncertainties of the GP fit are large.
    \item \textit{Feasibility screen} (Section~\ref{sec:feasibility}). Models with poor or failed fits are excluded from the main surrogate, and a second GP surrogate is fit to all of the models to identify where they lie. The Expected Improvement at each point is then weighted to keep new models out of these regions.
    \item \textit{Continued exploration} (Section~\ref{sec:exploration}). Additional models in each round are placed across the entire parameter space to search for any previously unresolved minima in $\chi^2$.
    \item \textit{Stopping rule} (Section~\ref{sec:convergence}). The best-fit parameters and their ranges are estimated from the GP surrogate after each round, and new rounds are started until the ranges on the best-fit parameters stop changing meaningfully.
    \item \textit{Error-bar rounds} (Section~\ref{sec:errorbar_rounds}). After the search stops, additional rounds fill in the region near the minimum so that accurate error bars on the best-fit parameters can be estimated.
\end{enumerate}
    Figure~\ref{fig:flowchart} shows how these ingredients combine in a run, with each ingredient labeled in bold. In the following sections, we first state more precisely the problem that SAGARI solves (Section~\ref{sec:sampling_problem}) and then describe the sampling space and each of the above ingredients in detail (Sections~\ref{sec:sampling_space}--\ref{sec:errorbar_rounds}). Finally, we discuss the calculation of the posterior from the final GP surrogate in Section~\ref{sec:posterior}.

\subsection{Statement of the Problem} \label{sec:sampling_problem}

    SAGARI has two goals, finding the best-fit parameters and determining their uncertainties. We write $f(\boldsymbol{\theta})$ for the smooth underlying $\chi^2$ surface, where $\boldsymbol{\theta}$ is the vector of the $d$ free parameters of the mass model (Equation~(\ref{eq:theta})). The best fit is the minimum of $f$, and the uncertainty of each parameter is the range over which $f$ lies within a few units of its minimum (for example, the conventional $\Delta\chi^2=1$ threshold for a $68\%$ interval on a single parameter). The measurement depends mostly on the second goal. A search that sends every new model toward the current minimum samples the bottom of one basin densely but leaves the edges of the acceptable region, and any second basin, unsampled. For this reason, SAGARI continues to explore the whole parameter space in every round (Section~\ref{sec:exploration}) and decides when to stop from smoothed parameter ranges (Section~\ref{sec:convergence}).

    Because the $\chi^2$ of each model scatters about $f$ (Section~\ref{sec:chi2_scatter}), we treat the $\chi^2$ of model $i$ as the smooth surface plus a scatter term,
\begin{equation}
    \chi^2_i = f(\boldsymbol{\theta}_i) + \varepsilon_i,
    \label{eq:obsmodel}
\end{equation}
    where $\boldsymbol{\theta}_i$ are the parameters of the model and $\varepsilon_i$ is Gaussian scatter with zero mean and an unknown standard deviation $\sigma_{\chi^2}$. This is an approximation, because the scatter is neither exactly Gaussian nor the same everywhere. It is, however, the simplest model that keeps the search from treating a downward fluctuation as a real minimum.

\subsection{Sampling Space} \label{sec:sampling_space}

    In many optimization problems, the free parameters have different units and can span several orders of magnitude. To treat them on an equal footing, SAGARI carries out all of its calculations in a unit hypercube, in which each free parameter is rescaled to the range $[0,1]$ by
\begin{equation}
    u_j =
    \begin{cases}
        \dfrac{\theta_j - a_j}{b_j - a_j}, & \text{linear axis},\\[2.2ex]
        \dfrac{\log_{10}\theta_j - \log_{10}a_j}{\log_{10}b_j - \log_{10}a_j}, & \text{logarithmic axis},
    \end{cases}
    \label{eq:unitmap}
\end{equation}
    where $\theta_j$ is the value of parameter $j$, $[a_j, b_j]$ are its bounds, and $u_j$ is its rescaled value. Together, the bounds define the search box, the region of parameter space that SAGARI explores. Equation~(\ref{eq:unitmap}) maps the search box onto the unit cube, and we write $\boldsymbol{u}=(u_1,\ldots,u_d)$ for the position of a model in the unit cube. We use a logarithmic axis for any parameter whose plausible range spans more than an order of magnitude. This choice has two consequences. First, a design that is uniform in $u$ is uniform in $\theta$ on a linear axis and uniform in $\log\theta$ on a logarithmic axis, and the choice of axis is therefore also a choice of prior. Second, because every distance used by the method is measured in $u$, the units of the parameters never enter the algorithm.

\subsection{Space-filling Start: Scrambled Sobol Sequences} \label{sec:sobol}

    Because the search has no information about where the minimum lies at the start of a run, the first round must cover the whole unit cube evenly. To do this, we draw it from a scrambled Sobol sequence \citep{Sobol1967, Owen1995, Owen1998}. A Sobol sequence has low discrepancy, meaning that its points fill the cube more evenly than independent random points. This property limits the size of the largest gap in the design, where a second solution could hide \citep{Niederreiter1992}. We generate the sequence with \texttt{SciPy} \citep{scipy2020} and randomize, or scramble, it following \citet{Matousek1998}. Each scramble seed gives an independent realization of the whole run, which allows us to repeat a run with many seeds and measure how often it succeeds (Section~\ref{sec:sampling_validation}).

    A Sobol design also projects onto the individual parameters better than a grid does. A grid of $n^d$ models takes only $n$ distinct values in each parameter, while a Sobol design of $N$ points takes $N$ distinct values in every parameter, and its projection onto any subset of the parameters is also evenly spread. The same argument motivates Latin-hypercube designs in orbit-superposition modeling \citep{Liepold2023_M87MBH, Pilawa2024}. Unlike a Latin hypercube, however, a Sobol sequence also balances its points across the nested subdivisions of the cube obtained by repeatedly halving its axes \citep{Niederreiter1992}. It can also be extended by any number of points by continuing the sequence. A Latin hypercube can be extended as well, but it is guaranteed to remain a Latin hypercube only when its size grows by a whole multiple, for example from $256$ to $512$ points \citep{Tong2006, Sallaberry2008}. Extending the sequence is important because the continued exploration in later rounds draws from the same sequence (Section~\ref{sec:exploration}).

\subsection{Noise-aware Surrogate} \label{sec:gp}

    To choose additional points in the parameter space, we need an inexpensive approximation of $f$ that also reports its own uncertainty. A GP regression provides both, and it is the standard surrogate for the Bayesian optimization of expensive functions \citep{Rasmussen&Williams2006, Shahriari2016}. A GP treats $f$ as a smooth random function, whose values at two points are correlated by an amount that depends on their separation through a covariance kernel. Before each round, we fit the GP to the $\chi^2$ of the models already computed. At any point in the unit cube, the fitted GP then predicts two quantities. The first is a mean, $\mu$, which is our estimate of $f$ at that point. The second is a standard deviation, $s_f$, which is the uncertainty of that estimate. We call $s_f$ the latent standard deviation, because it describes the uncertainty of the smooth surface $f$ and excludes the scatter of individual models. Where models lie close together, their $\chi^2$ values pin down $f$, and $s_f$ is small. Far from every model, the GP has little information about $f$. There, $s_f$ is large, and the mean approaches a constant level, the prior mean of the GP, which by default is the average $\chi^2$ of the models. We set its kernel parameters by maximizing the marginal likelihood of the models \citep{Rasmussen&Williams2006}, using the Gaussian-process regression module of scikit-learn \citep{sklearn2011}. We make three choices for this surrogate.

    First, the GP includes a white-noise term, often called a \emph{nugget}, which represents part of the variation between models as random scatter separate from the smooth structure in the $\chi^2$ surface \citep{Rasmussen&Williams2006, Gramacy&Lee2012}. The fitted nugget gives our estimate of the scatter $\sigma_{\chi^2}$ in Equation~(\ref{eq:obsmodel}). We write this estimate as $\hat{\sigma}_{\chi^2}$ (Section~\ref{sec:chi2_scatter}). Because it comes from the models themselves, it requires no repeated models at the same parameters. A new model would scatter about $\mu$ with the predictive standard deviation $s_y=(s_f^2+\hat{\sigma}_{\chi^2}^2)^{1/2}$. SAGARI uses $\hat{\sigma}_{\chi^2}$ throughout, as the unit of the training window below, as the temperature of the stopping rule (Section~\ref{sec:convergence}), and as the scale of the difference in $\chi^2$ below which two models cannot be distinguished.

    Second, we use a Mat\'ern kernel of order $5/2$ with a separate length scale for each parameter, a standard choice in Bayesian optimization \citep{Rasmussen&Williams2006, Snoek2012, Shahriari2016}. This kernel describes functions that are twice differentiable. The commonly used squared-exponential kernel assumes that the function is infinitely smooth, which is a poor description of our $\chi^2$ surfaces. Early in a run, when the models are sparse, a squared-exponential kernel can absorb real structure into its nugget and overestimate the scatter severely.

    Third, we fit the surrogate only to the models near the minimum. The $\chi^2$ surface changes by only a few $\hat{\sigma}_{\chi^2}$ across the basin that contains the solution but by orders of magnitude across the full search box, and a kernel with a single set of length scales cannot describe both. When the surrogate is fitted to every model, it adopts short length scales to follow the steep walls of the basin and then predicts the interior of the basin poorly. Its predictions there can lie far below the $\chi^2$ that new models in the basin actually return. We therefore fit it only to the models whose $\chi^2$ lies within a fixed multiple of $\hat{\sigma}_{\chi^2}$ of the lowest $\chi^2$ of all models, a range that we call the training window. We take the scatter that sets the window from a preliminary fit to the models with the lowest $\chi^2$.

    Two requirements set how large this multiple can be. It cannot be too small, or the window will not contain the region from which we derive the intervals, i.e. within $\Delta\chi^2 = 10 + 2\hat{\sigma}_{\chi^2}$ of the minimum (Section~\ref{sec:errorbar_rounds}), and the walls that bound it. For any scatter of $\hat{\sigma}_{\chi^2}\ge5$, this region lies within $4\hat{\sigma}_{\chi^2}$ of the minimum. It also cannot be too large, or the window will include the steep regions far from the minimum, where $\chi^2$ rises by hundreds of $\hat{\sigma}_{\chi^2}$. We adopt a multiple of $30\max(\hat{\sigma}_{\chi^2},1)$, which lies well between these two limits and keeps the window from collapsing when the fitted scatter is very small.

    If fewer than $10d$ models lie inside the window, we fit the $10d$ models with the lowest $\chi^2$ instead, so that the surrogate has several models per parameter to set its length scales. During the search, before the error-bar rounds, we also cap the fit at the $300$ models with the lowest $\chi^2$, which keeps each fit to a few seconds, because the cost of fitting a GP grows as the cube of the number of models. After the search, we raise this cap to $1000$ (Section~\ref{sec:errorbar_rounds}). The downside of the window is that the surrogate does not see the models outside it, which we address with a feasibility screen (Section~\ref{sec:feasibility}).

\subsection{Targeted Refinement by Expected Improvement} \label{sec:gpei}

    Each round after the first, which we call a refinement round, places most of its models where the surrogate predicts the largest Expected Improvement \citep[EI;][]{Mockus1975, Jones1998}. The improvement of a new model is the amount by which its $\chi^2$ falls below a reference value $\chi^2_\mathrm{inc}$, called the incumbent, or zero if its $\chi^2$ is higher. The expectation of this improvement under the Gaussian prediction of the surrogate is
\begin{equation}
    \mathrm{EI} = \left(\chi^2_{\mathrm{inc}} - \mu\right)\Phi(z) + s_y\,\phi(z),
    \qquad
    z = \frac{\chi^2_{\mathrm{inc}} - \mu}{s_y},
    \label{eq:ei}
\end{equation}
    where $\mu$ and $s_y$ are evaluated at a candidate point, and $\Phi$ and $\phi$ are the cumulative distribution and density functions of the standard normal distribution, respectively \citep{Jones1998}. The first term rewards a candidate that the surrogate expects to have a low $\chi^2$, and the second rewards a candidate about which the surrogate is uncertain. Because $s_y$ includes the scatter, EI is the improvement expected from a new, noisy model. We make four further choices to adapt EI to a noisy $\chi^2$.

    \textit{The incumbent comes from the surrogate.} The usual incumbent is the lowest $\chi^2$ of all models, which is appropriate only when the models have no scatter. With scatter, a single model that scatters low sets a target that the smooth surface rarely reaches. The first term of Equation~(\ref{eq:ei}) is then negative almost everywhere, and EI is driven mostly by the uncertainty of the surrogate. We take as the incumbent the lowest value of the surrogate mean at any model already computed, a standard choice for noisy evaluations \citep{Huang2006, Picheny2013}.

    \textit{Candidates cover both the whole unit cube and the region near the minimum.} Finding the exact maximum of EI is itself an optimization problem. We therefore evaluate EI at a large set of trial points, called candidates, and choose the models of the round from those with the highest EI. Most of the candidates are spread uniformly over the unit cube, which finds the broad structure of EI everywhere, but these are too far apart to resolve a narrow minimum. We therefore add candidates close to the models with the lowest predicted $\chi^2$, at a range of distances, so that they cover both a narrow valley and its surroundings. We draw new candidates in every round. The numbers of candidates and their distances are listed in the package documentation.

    \textit{Each round is kept spread out.} Choosing many models at once raises another problem. Simply taking the candidates with the highest EI would place them all at the same optimum, because EI for one point does not account for the other points in the same round. The exact criterion for a whole round of models is not tractable for rounds of this size \citep{Ginsbourger2010}. We select candidates in order of decreasing EI and skip any candidate that lies too close to one already selected. We set this minimum separation to $0.04$ in the unit cube, below which the scatter of nearby models becomes partly correlated and such models add little independent information to the surrogate (an empirical measurement of this scale, from a real galaxy, is reported in a companion paper, Waters \& G\"ultekin, in prep.). The separation applies only within a round, and later rounds can still place models closer together.

    \textit{Isolated low models are checked.} With many noisy models, a single model can scatter low enough to look like a narrow minimum that no other model has sampled. To tell such a model apart from a real, narrow minimum, we check models that lie within $2\hat{\sigma}_{\chi^2}$ of the lowest $\chi^2$ but have no other model nearby. Around each one, we add a model on either side of it along each axis, at a distance of $0.03$ in the unit cube, close enough to sample the same minimum. A real minimum should remain low in these neighboring models, while a model that is low only because of scatter should not.

    The distances of $0.04$ and $0.03$ are package defaults in the unit cube, which we used without tuning for every analysis in this paper. A search box that is much larger or smaller relative to the width of its minimum may need different values.

\subsection{Feasibility Screen} \label{sec:feasibility}

    Because the main surrogate sees only the models in its training window, a region in which every model failed or returned a very large $\chi^2$ looks unexplored to it, and EI keeps sending new models there. To prevent this, we fit a second GP, the feasibility GP, to all of the models. It is fitted to $\log_{10}(\chi^2 - \chi^2_\mathrm{min} + 20)$, where $\chi^2_\mathrm{min}$ is the lowest $\chi^2$ of all models, and failed models are assigned the worst value observed. The logarithm compresses the large range of $\chi^2$ across the search box into one that a GP can describe, and the offset of $20$ keeps the fitted values finite and insensitive to the scatter near the minimum. Because the logarithm makes this surface comparatively smooth, the feasibility GP uses a squared-exponential kernel. We then multiply the EI of each candidate by the probability, according to the feasibility GP, that the $\chi^2$ of the candidate lies inside the training window. This product is the feasibility-weighted EI of constrained Bayesian optimization \citep{Gelbart2014}, with the constraint that a candidate lie in the region that the main surrogate describes. It keeps new models out of regions that earlier models have already ruled out.

\subsection{Continued Exploration} \label{sec:exploration}

    We reserve $35\%$ of the models of each round to continue the Sobol sequence (Section~\ref{sec:sobol}) over the whole unit cube. This share addresses the tension described in Section~\ref{sec:sampling_problem} between finding the minimum and mapping the region around it. Because EI favors the region near the current minimum, and the feasibility screen keeps models out of regions already ruled out, exploration must be imposed explicitly. We chose the share of $35\%$ by testing it against the archived grid of NGC~3258. For each proposed model, we used the value of its nearest archived point, and the test needed no new models. Smaller shares found the published minimum less reliably over $20$ independent trials: shares of $15\%$ and $25\%$ recovered it in $18$ and $19$ of $20$, respectively, compared with all $20$ for $35\%$.

    Continued exploration allows the search to resolve minima that the first round missed. Although the first round has $256$ distinct values along each axis, its typical spacing in a four-dimensional unit cube is comparable to that of a grid with only four values per axis ($256^{1/4}=4$). A narrow minimum can therefore lie entirely between its points. Refinement models rarely find such a minimum, because EI favors the region near the current minimum, and a minimum that no model has sampled leaves no trace in the surrogate. Because the exploration models extend the same Sobol sequence, they fill the gaps left by the earlier points, and the combined design keeps the low discrepancy described in Section~\ref{sec:sobol}. The longer the search continues, the more finely it covers the unit cube.

    Once an exploration model lands in a new low-$\chi^2$ region, the rest of the method takes over. If its $\chi^2$ lies inside the training window, the model enters the main surrogate, the surrogate mean drops in that region, and EI directs refinement models there in the next round. If it lies within $2\hat{\sigma}_{\chi^2}$ of the lowest $\chi^2$ and has no neighbors, the check of isolated low models (Section~\ref{sec:gpei}) adds models around it to confirm or reject it. A new minimum that is comparable to or deeper than the current one can also shift the monitored ranges (Section~\ref{sec:convergence}), which can delay the search from stopping until those ranges settle again.

    Exploration therefore has no stopping rule of its own, and it ends when the search stops. Running it in the same rounds as the refinement lets its amount adapt to the problem. A problem with several minima that the search discovers keeps the search running longer and therefore receives more exploration.

\subsection{Stopping Rule} \label{sec:convergence}

    Because the lowest $\chi^2$ of all models is not a reliable estimate of the minimum (Section~\ref{sec:chi2_scatter}), we monitor the search with a smoothed estimate. To do this, we fit a third GP, the monitoring surrogate. Unlike the feasibility GP (Section~\ref{sec:feasibility}), it is fitted to $\chi^2$ itself, with the same kernel and training window as the main surrogate. It differs from the main surrogate only in its prior mean, the constant level that its mean approaches far from every model (Section~\ref{sec:gp}). For the main surrogate, this level is the average $\chi^2$ of the models. For the monitoring surrogate, it is a pessimistic level, well above the $\chi^2$ of a typical point in the search box. An unexplored region therefore looks poor to the monitoring surrogate, which keeps it from appearing as a spurious low region.

    To set this level, we evaluate the feasibility GP at many random points spread uniformly over the unit cube and take the median of the $\Delta\chi^2=\chi^2-\chi^2_\mathrm{min}$ that it predicts there. This median describes a typical point of the search box, and the level is $\chi^2_\mathrm{min}$ plus ten times the median. We use random points because the models themselves concentrate near the minimum as the search proceeds, and their median would make the level drift downward. An uncapped level can pull the kernel to length scales longer than the search box, as it bridges a tight cluster of training models to a level far above them, and the resulting surrogate can develop spurious dips far from any model. We therefore cap the level at the lowest $\chi^2$ of the training models plus ten times their range in $\chi^2$, which limits how far above the training values it can lie.

    The monitoring surrogate also treats models outside the training window differently from the main surrogate. The main surrogate drops them and relies on the feasibility screen (Section~\ref{sec:feasibility}) to keep new models out of the regions they mark as poor. For the monitoring surrogate, we add back any out-of-window model for which the fit predicts a $\chi^2$ below the window's own highest $\chi^2$. We assign that model the window's highest $\chi^2$ and refit, repeating this step up to three times. A model far above the window still shows that the surface is bad where it sits, and without this step the monitoring surrogate can extend a spurious valley into the gap that such models surround.

    We then use the monitoring surrogate to define a distribution over the parameters that favors points where it predicts a low $\chi^2$. To represent this distribution, we draw a large set of random points uniformly over the unit cube, with new points each round, and give each point the weight
\begin{equation}
    \pi \propto \exp\!\left[-\frac{\mu-\mu_\mathrm{min}}{2T}\right],
    \qquad T = \max(\hat{\sigma}_{\chi^2}, 1),
    \label{eq:temper}
\end{equation}
    where $\mu$ is the surrogate mean at the point and $\mu_\mathrm{min}$ is its minimum. The points keep their positions, and the weights alone make them a sample of the distribution. With $T=1$, this weight would be the relative likelihood $\exp(-\Delta\chi^2/2)$. We set $T=\max(\hat{\sigma}_{\chi^2},1)$ because models whose $\chi^2$ differ by less than the scatter cannot be meaningfully ranked, and with $T=1$ the weights would treat such differences as real. The resulting distribution is intentionally at least as broad as a likelihood, and we use it only to monitor a run. The quoted uncertainties come from the posterior described in Section~\ref{sec:posterior}.

    The monitored range of each parameter extends from the weighted 16th to the weighted 84th percentile of its values at these points. When two solutions lie within the scatter of each other, the best-fit value, the location of the minimum of the monitoring surrogate, can jump from one solution to the other between rounds, while the range that covers both stays stable. We therefore monitor the range. We call the best-fit value and the monitored ranges together the smoothed estimate.

    The search stops when, for both $\Mbh$ and $\Upsilon$, each end of the monitored range has moved by less than $0.2$ of the width of the range since the previous round. For logarithmic parameters, the shifts and the widths are measured in $\log_{10}$. We apply the rule only to $\Mbh$ and $\Upsilon$, because the halo parameters are nuisance parameters whose ranges may remain broad. At least two refinement rounds must also be complete, which reduces the chance that the search stops in the wrong basin before continued exploration finds a narrow, deeper one.

\subsection{Error-bar Rounds} \label{sec:errorbar_rounds}

    The stopping rule tells us when the monitored ranges have stopped changing, but not when the parameter uncertainties are well determined. EI concentrates models at the minimum, and the stopping rule monitors a range broadened by the temperature $T$. Neither guarantees that the $\chi^2$ surface is well known where the quoted intervals end. After the search stops, we therefore run error-bar rounds, which choose models differently and have their own stopping rule.

    The error-bar rounds use the monitoring surrogate (Section~\ref{sec:convergence}), fitted to every model inside the training window, with its cap of $300$ models raised to $1000$. Because the training window holds fewer than $1000$ models for both galaxy reruns (Section~\ref{sec:val_rerun}), the window alone decides which models are used. In a benchmark trial with enough rounds, the window can still hold more than $1000$ models, and the surrogate is then fit to the $1000$ with the lowest $\chi^2$ within it. This change is necessary because the error-bar rounds fill the valley around the minimum densely. With the cap left at $300$, the models with the lowest $\chi^2$ would span only a narrow range in $\chi^2$. The refitted surrogate would then lose the walls of the valley and could extrapolate a spurious minimum into an empty corner of the search box.

    Each round places most of its models evenly over the region that the surrogate predicts to lie within $\Delta\chi^2 = 10 + 2\hat{\sigma}_{\chi^2}$ of its minimum, approximately the joint $95\%$ region for four parameters widened by the scatter. These models are the first points of a Sobol sequence that fall inside this region, and they cover it evenly.

    At each value of a parameter, the profile is the lowest $\chi^2$ that the surrogate predicts over all values of the other parameters. The remaining models improve the uncertainty estimate of each parameter, which is set by where the profile rises at the ends of its range. We place a model at the profile's minimum for each of a set of values spread evenly over the range in which the profile lies within $\Delta\chi^2 = 10 + 2\hat{\sigma}_{\chi^2}$ of its minimum, and slightly beyond both ends of that range.

    Each error-bar round also tests the surrogate. Before the round is computed, we record the mean $\mu$ and predictive standard deviation $s_y$ that the surrogate predicts for each of its models. Once the round is computed, we compare the $\chi^2$ of each model with this prediction through $z=(\chi^2-\mu)/s_y$. The surrogate was fitted before these models existed, and these out-of-sample residuals therefore test how well it predicts new models. For a well-calibrated surrogate, they follow a unit normal distribution, and a cluster of models well below their predictions would mark a region where the surface was wrong. We then recompute the profiles and record the latent standard deviation of the surrogate at each end of each interval.

    The error-bar rounds stop when two conditions hold for $\Mbh$ and $\Upsilon$. First, the latent standard deviation must be at most $3$ at both ends of two intervals on each parameter. The narrower interval is where the profile lies within $\Delta\chi^2=4$ of its minimum, the conventional threshold for an approximately $95\%$ interval for a single parameter. The wider interval is where it lies within $\Delta\chi^2=10$, which we also report as a conservative range.
    Second, those ends must have moved by less than $0.2$ of the interval width during the round. Both conditions can in principle be met after a single error-bar round. Because the threshold of the first condition is in units of $\chi^2$, large model-to-model scatter can make it difficult to reach within a practical model budget. If the uncertainty threshold is not reached, we stop the rounds when, in our judgment, further sampling is unlikely to change the intervals appreciably. We take profile minima only where models constrain the surrogate, which we define as where its latent standard deviation is below $2\hat{\sigma}_{\chi^2}$. A lower value elsewhere is an extrapolation and is not used to derive the intervals.

\subsection{From the Surrogate to the Posterior} \label{sec:posterior}

    Because the scatter (Section~\ref{sec:chi2_scatter}) makes the models with the lowest $\chi^2$ unreliable estimates of the minimum, we derive the parameter constraints from the final monitoring surrogate, fitted as described in Section~\ref{sec:errorbar_rounds}. We take its mean $\mu(\boldsymbol{u})$ as $\chi^2$ and define the posterior on the unit cube, $p(\boldsymbol{u})\propto\exp[-\mu(\boldsymbol{u})/2]$, with a uniform prior in $\boldsymbol{u}$ (Equation~(\ref{eq:unitmap})). Because the surrogate takes only a fraction of a second to evaluate, we can sample this posterior with a standard Markov chain Monte Carlo (MCMC) method. This draws samples of $\boldsymbol{u}$ whose density follows the posterior, each mapped to physical parameters $\boldsymbol{\theta}$ through Equation~(\ref{eq:unitmap}). We use the \texttt{emcee} ensemble sampler \citep{emcee}.

    The surrogate is reliable only near the models to which it was fitted. In a region with no models, such as an empty corner of the search box, it can extend a downward trend in $\chi^2$ and predict values lower than any model has measured. An MCMC sampler would move toward such a region and could settle there. We therefore exclude these regions from the posterior. The latent standard deviation $s_f$ (Section~\ref{sec:gp}) is small near the models and large far from them, and we set the posterior to zero wherever $s_f$ exceeds $2\hat{\sigma}_{\chi^2}$. The sampler then stays in the regions that the models constrain.

    We refer to this distribution as a posterior, but it differs from a true posterior in three ways. First, the orbital weights are not marginalized. Because each $\chi^2$ is effectively the minimum over weights of the regularized fit (Section~\ref{sec:weights}), $\exp(-\chi^2/2)$ is a profile likelihood in the weights, as is standard in orbit-superposition modeling \citep{Magorrian2006}. Second, it is a likelihood only if the residuals are independent and Gaussian with the adopted uncertainties \citep{Houghton2006}. They are not exactly, because each observed LOSVD is resampled onto correlated velocity bins (Section~\ref{sec:weights}), and the adopted uncertainties may also act as an error budget for the model in addition to measurement noise. Third, the model-to-model scatter enters only through the surrogate. It is the nugget that the GP separates from the smooth surface, and the surface we sample is the latent mean $\mu$, from which the scatter has been removed. With these caveats, the resulting intervals are credible intervals under the adopted priors. We also quote $\Delta\chi^2$ profile intervals, which do not depend on the prior density within the search box.

    This posterior treats the surrogate mean as exact. The surrogate is itself fitted to noisy models, however, and its uncertainty can change the relative weight of competing solutions. We include this uncertainty in a surrogate-marginalized posterior, which is this posterior averaged over the surfaces that the surrogate allows. To compute it, we draw many possible surfaces from the surrogate, each differing from its mean within its latent uncertainty. For each surface, we reweight the posterior samples by how much that surface raises or lowers $\chi^2$ at each sample. We then combine the reweighted posteriors of all surfaces with equal weight. These draws use the latent uncertainty $s_f$, which excludes the scatter, so that the scatter is not counted twice.

\section{Validation} \label{sec:sampling_validation}

    To test SAGARI's robustness, we first check whether it recovers a known answer. We validate it in two ways. We (1) test it on a synthetic benchmark and (2) repeat two published analyses with SAGARI, computing every model anew.

\subsection{A Two-basin Benchmark} \label{sec:val_benchmark}

    We first test whether SAGARI can find a narrow minimum that a grid would miss, using a $\chi^2$ surface whose answer is known. For this purpose, we constructed a synthetic $\chi^2$ surface over the four parameters $(\Mbh,\ \Upsilon,\ v_c,\ r_c)$ of a mass model with a central point mass, a stellar component, and a dark matter halo. The surface contains a broad, shallow basin and a narrow, tilted, deeper basin. Its shape follows the $\chi^2$ surface of an earlier, exploratory Schwarzschild search of a real early-type galaxy, which we call the pilot search (Appendix~\ref{app:benchmark}). The narrow basin is deeper than the broad one by about one standard deviation of the scatter described below, as in a real analysis in which competing minima can differ by less than the scatter.

    We added Gaussian scatter with $\sigma\approx50$ to each evaluation. This is larger than the typical values we measure in Section~\ref{sec:val_rerun} ($\hat{\sigma}_{\chi^2}$ of $10.6$ and $8$ for NGC~5102 and NGC~3258), and we use it because it makes the benchmark a harder test of how a method treats the scatter.

    We use this benchmark for two tests.
\begin{enumerate}
    \item \textit{Comparison of methods}. We compare SAGARI with simpler methods and with versions of itself in which one choice is changed, on the benchmark surface and on a version with a region of failed models (Table~\ref{tab:benchmark}).
    \item \textit{Complete analysis}. We run the full analysis, with the stopping rule, the error-bar rounds, and the posterior, to compare its reported intervals with the known interval (Table~\ref{tab:coverage}).
\end{enumerate}

\begin{figure*}[t!]
    \centering
    \includegraphics[width=1.0\textwidth]{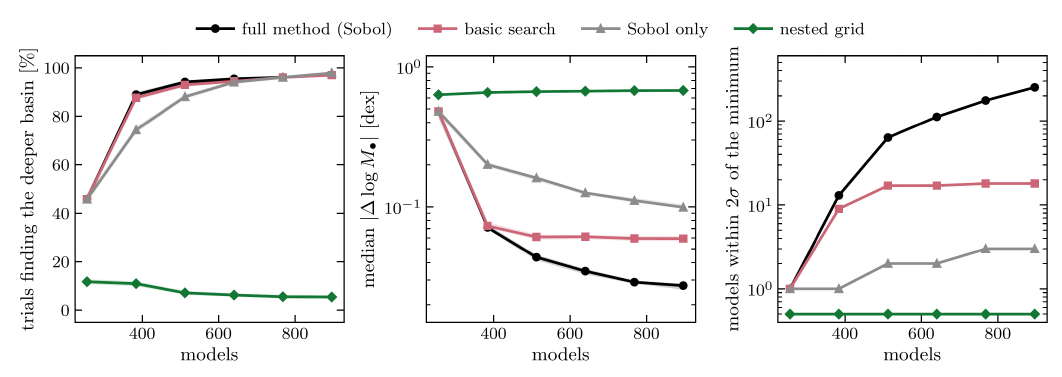}
    \caption{Validation of SAGARI on the two-basin benchmark (Section~\ref{sec:val_benchmark}), for four of the methods of Table~\ref{tab:benchmark}, scored after each round. The basic search is SAGARI without the parts that make it robust to the scatter. Left: the percentage of trials that found the deeper basin. Middle: the median absolute error in $\log\Mbh$. Right: the median number of models near the deeper minimum, with a median of zero plotted at the bottom of the panel. The narrow shaded bands around the curves are the $16$--$84\%$ bootstrap ranges of each statistic over the $1000$ trials. At every number of models, the full method is as good as or better than the other methods, within these uncertainties.}
    \label{fig:validation}
\end{figure*}

{\setlength{\tabcolsep}{3pt}
\begin{deluxetable}{lcccccc}[tb!]
\tabletypesize{\footnotesize}
\tablewidth{0pt}
\tablecaption{Results of the two-basin benchmark \label{tab:benchmark}}
\tablehead{\colhead{} & \multicolumn{4}{c}{Success (\%)} & \colhead{Error} & \colhead{Models} \\
\colhead{} & \multicolumn{4}{c}{after $N$ evaluations} & \colhead{(dex)} & \colhead{near min.} \\
\cline{2-5}
\colhead{Method} & \colhead{$256$} & \colhead{$384$} & \colhead{$512$} & \colhead{$896$} & \colhead{} & \colhead{}}
\startdata
\multicolumn{7}{l}{Benchmark} \\
\quad Full method (Sobol)\tablenotemark{a} & $46$ & $89$ & $94$ & $97$ & $0.027$ & $253$ \\
\quad Full method (LHC)            & $43$ & $83$ & $90$ & $93$ & $0.027$ & $238$ \\
\quad Full method (no noise)       & $22$ & $20$ & $19$ & $18$ & $0.71$  & $2$ \\
\quad Basic search                 & $46$ & $88$ & $93$ & $97$ & $0.059$ & $18$ \\
\quad Sobol only                   & $46$ & $74$ & $88$ & $98$ & $0.099$ & $3$ \\
\quad LHC only                     & $43$ & $69$ & $81$ & $97$ & $0.109$ & $3$ \\
\quad Nested grid                  & $12$ & $11$ & $7$  & $5$  & $0.68$  & $0$ \\
\multicolumn{7}{l}{With a failure region} \\
\quad Full method (Sobol)\tablenotemark{a} & $46$ & $90$ & $97$ & $99$ & $0.024$ & $278$ \\
\quad Full method (LHC)            & $44$ & $83$ & $94$ & $97$ & $0.024$ & $265$ \\
\quad Full method (no noise)       & $24$ & $18$ & $16$ & $17$ & $0.71$  & $2$ \\
\quad Basic search                 & $46$ & $86$ & $94$ & $97$ & $0.059$ & $20$ \\
\quad Sobol only                   & $46$ & $74$ & $88$ & $98$ & $0.105$ & $3$ \\
\quad LHC only                     & $44$ & $69$ & $82$ & $97$ & $0.111$ & $3$ \\
\quad Nested grid                  & $12$ & $11$ & $8$  & $6$  & $0.68$  & $0$ \\
\enddata
\tablenotetext{a}{SAGARI as described in Section~\ref{sec:sampling}, with a Sobol design and a noise term in the surrogate. The next two rows each change one of these choices.}
\tablecomments{Each row is $1000$ trials. Success is the percentage of trials in which the best-fit value of the smoothed estimate lies in the deeper basin after $N$ models. Its $95\%$ binomial uncertainty is at most $\pm3$ percentage points. Error is the median absolute error in $\log\Mbh$ after $896$ models. Models near min.\ is the median number of models after $896$ models whose noise-free $\chi^2$ lies within $2\sigma$ of the deeper minimum. LHC stands for Latin hypercube. Because all methods use the same seeds, their trials can be compared in pairs. After $896$ models, the two found the deeper basin in the same trial about $90\%$ of the time. Among the trials in which only one did, it was the full method (Sobol) $2.5$ times as often ($70$ of $98$).}
\end{deluxetable}
}

    The comparison includes seven methods (Table~\ref{tab:benchmark} and Figure~\ref{fig:validation}). Each method was run in $1000$ trials, and each trial computed $896$ models, the first round of $256$ and five rounds of $128$. The first three methods are versions of SAGARI that differ in a single choice, which demonstrates how much that choice matters.
\begin{itemize}
    \item \textit{Full method (Sobol)}: SAGARI as described in Section~\ref{sec:sampling}.
    \item \textit{Full method (LHC)}: the full method with Latin hypercubes (LHC) in place of the Sobol sequence, in the first round and in the exploration models of every later round. Because a later round cannot extend the first design as a Latin hypercube (Section~\ref{sec:sobol}), each round draws a new one.
    \item \textit{Full method (no noise)}: the full method with the nugget fixed at a negligible value, which makes the surrogate pass through every $\chi^2$ exactly. Every quantity defined in units of $\hat{\sigma}_{\chi^2}$ then uses $\hat{\sigma}_{\chi^2}=1$, as in a method that ignores the scatter. The training window, for example, spans only $30$ in $\chi^2$.
\end{itemize}
    The other four methods are simpler alternatives.
\begin{itemize}
    \item \textit{Basic search}: SAGARI without the parts that make it robust to the scatter. Among other differences, it fits the surrogate to every model with a squared-exponential kernel, takes the lowest $\chi^2$ of all models as the incumbent, and does not check isolated low models (Appendix~\ref{app:benchmark} lists every difference).
    \item \textit{Sobol only} and \textit{LHC only}: every model is placed by the space-filling design alone, without a surrogate.
    \item \textit{Nested grid}: the approach of most published analyses. A coarse grid of four values per parameter is followed by finer grids, each centered on the model with the lowest $\chi^2$ so far and half the extent of the previous one (Appendix~\ref{app:benchmark}).
\end{itemize}

    After each round, we compute the smoothed estimate of Section~\ref{sec:convergence} from all of the models of the trial up to that round. This estimate is the result that the method would report if it stopped at that point. We fit it with the cap of $1000$ models used for the final constraints (Section~\ref{sec:errorbar_rounds}), and for the method without a noise term, we fit it without a noise term as well. From this estimate, we record three quantities. A trial succeeds if the best-fit value lies in the deeper basin. Its error is the absolute difference between the best-fit $\log\Mbh$ and the true value. Because a method can find the right basin while still placing few models near its minimum, leaving the minimum itself poorly characterized, we also count the models near the deeper minimum, meaning those whose noise-free $\chi^2$ lies within $2\sigma$ of it. This count measures how strongly each method concentrates its evaluations near the deeper minimum, complementing the localization error.

    We repeated the comparison on a version of the surface with a region of failed models, to test performance in the presence of failed and poor models (Section~\ref{sec:feasibility}). This region covers $15\%$ of the search box. Within it, $15\%$ of the models fail and the rest return a very large $\chi^2$, as in the part of a real parameter space where the models cannot reproduce the light (Section~\ref{sec:weights}). Table~\ref{tab:benchmark} lists the three quantities for both versions of the surface, and Figure~\ref{fig:validation} shows them after every round for four of the methods.

    In the second test, we used the stopping rule, the surrogate-marginalized posterior (Section~\ref{sec:posterior}), and three error-bar rounds fixed for every trial. For this test only, we omitted the level cap and the handling of out-of-window models (Section~\ref{sec:convergence}). We ran $300$ trials with the benchmark scatter of $\sigma\approx50$ and $300$ with $\sigma=10$, closer to the scatter found in a well-constrained real analysis. Near the deeper minimum, the true posterior in $\log\Mbh$ is a Gaussian with a standard deviation of $0.056$~dex (Appendix~\ref{app:benchmark}). We compare the reported $16$--$84\%$ interval of $\Mbh$ with this true interval, by its width and by the offset of its median. We also record how many searches met the stopping rule and ended in each basin, and the rms of the out-of-sample residuals of the error-bar rounds. Table~\ref{tab:coverage} lists the results.

    Of the choices we tested, the noise term has the largest effect. Without it, the surrogate passes through every model and treats the scatter as structure in the surface (Section~\ref{sec:chi2_scatter}). The search then sent new models toward models that scattered low, rarely sampled the narrow basin, and found the deeper basin in fewer than a fifth of the trials after $896$ models.

    The nested grid failed for a different reason. Its coarse grid had no point near the bottom of the narrow basin, and its best points there lay about $2\sigma$ above that minimum, higher than its best points in the broad basin. Each refinement therefore moved further into the broad basin, and the grid found the deeper basin less often after every refinement.

    The other methods found the deeper basin in nearly every trial once they had computed all $896$ models, but they differ in how quickly and how accurately they did so. Space filling alone needs many models before one lands in the narrow basin, and it places only a few models near the deeper minimum. Its estimate of the minimum is therefore poor even when it finds the right basin. The searches guided by a surrogate found the basin sooner and then concentrated their models near its minimum. The two versions of the full method with a noise term placed far more models there than the simpler alternatives, including the basic search, which stopped adding models near the minimum after its first few rounds (Figure~\ref{fig:validation}). As a result, the error of the full method fell with every round, and after $896$ models it was two to four times smaller than that of the basic search and of space filling alone.

    The choice of space-filling design had a smaller but consistent effect. With Latin hypercubes in place of the Sobol sequence, the full method found the deeper basin less often at every number of models, and space filling alone found it less often after $384$ and $512$ models. The paired trials in the notes to Table~\ref{tab:benchmark} support a systematic difference between the designs. The full method with Latin hypercubes had the same overall median error as the full method with the Sobol sequence (Table~\ref{tab:benchmark}), consistent with the refinement models setting the final accuracy. We attribute the difference in success rates to the way each design adds points. An independent Latin hypercube does not avoid the points of earlier rounds, while the continued Sobol sequence fills the gaps between them (Section~\ref{sec:exploration}).

    The region of failed models did not hurt the full method's success rate, which stayed close to its rate without the region. With this region, the full method succeeded slightly more often than the basic search.

\begin{deluxetable}{lcc}[tb!]
\tabletypesize{\footnotesize}
\tablecaption{Complete-analysis benchmark test \label{tab:coverage}}
\tablehead{\colhead{} & \colhead{$\sigma\approx50$} & \colhead{$\sigma=10$}}
\startdata
Searches that met the stopping rule       & $299$ & $292$ \\
Median models at the stop                 & $640$ & $640$ \\
Searches ended in the broad basin\tablenotemark{c}         & $12$  & $7$ \\
Interval width / true width\tablenotemark{a}   & $1.15$ & $1.01$ \\
Median offset / half-width\tablenotemark{a}    & $0.29$ & $0.11$ \\
Out-of-sample rms\tablenotemark{b}         & $0.95$ & $1.00$ \\
\enddata
\tablenotetext{a}{Median over the trials that ended in the deeper basin, for the $16$--$84\%$ interval of $\Mbh$. Median offset is $|{\rm median} - {\rm true}|$ in $\log\Mbh$, divided by the half-width of the reported interval.}
\tablenotetext{b}{Median, over the error-bar rounds, of the root-mean-square of $z=(\chi^2-\mu)/s_y$ for that round's models, computed from the surrogate fitted before the round (Section~\ref{sec:errorbar_rounds}). A well-calibrated surrogate, whose predicted uncertainty $s_y$ matches how far new models actually fall from its prediction $\mu$, gives an rms close to $1$.}
\tablenotetext{c}{All of these trials at $\sigma\approx50$, and all but one at $\sigma=10$, also met the stopping rule above.}
\tablecomments{Each column is $300$ trials of the full method with the stopping rule, three error-bar rounds, and the surrogate-marginalized posterior, without the level cap or the handling of out-of-window models (Section~\ref{sec:convergence}).}
\end{deluxetable}

    Nearly every search met its stopping rule, and only a few ended in the broad basin (Table~\ref{tab:coverage}). Among the trials that ended in the deeper basin, the median interval width matched the true width at $\sigma=10$ and was $15\%$ larger at $\sigma\approx50$. The out-of-sample residuals had an rms close to $1$, as expected for a well-calibrated surrogate.

    Of the seven methods, the full method with the Sobol sequence performed best overall. By $896$ models, it found the deeper basin about as often as the basic search and the space-filling designs, within the uncertainties of Table~\ref{tab:benchmark}, but it reached that rate sooner. It also located the minimum most accurately and was not affected by a region of failed models. Its noise term was essential, and continuing the Sobol sequence was more reliable than drawing independent Latin hypercubes.

\subsection{Reruns of Published Analyses} \label{sec:val_rerun}

    We next test SAGARI on real $\chi^2$ surfaces by repeating the published stellar-dynamical black hole mass analyses of NGC~5102 \citep{Waters2026} and NGC~3258 \citep{Waters2024}. SAGARI recovers the published mass of NGC~5102 with $36$ times fewer models than the original grid, and of NGC~3258 with $12$ times fewer (Table~\ref{tab:rerun}). We compute every model anew with the current implementation of the orbit-superposition code (Section~\ref{sec:weights}). Each rerun uses the published search box and free parameters. Because the monitoring surrogate of a real galaxy can show the failure modes that motivated the level cap and the handling of out-of-window models (Section~\ref{sec:convergence}), both reruns use them. This test uses the real $\chi^2$ surface and scatter of each galaxy, unlike the synthetic benchmark of Section~\ref{sec:val_benchmark}, and it also tests SAGARI's own choice of models. An archive resampling would test the search only at model locations already available.

    For NGC~5102, the rerun met the stopping rule (Section~\ref{sec:convergence}) after $640$ models. During the error-bar rounds, the latent standard deviation at the wider ($\Delta\chi^2=10$) interval varied between about $3.5$ and $5$ from round to round. It remained above the threshold of $3$ (Section~\ref{sec:errorbar_rounds}) even once the interval itself had stopped moving. The narrower ($\Delta\chi^2=4$) interval already satisfied the original threshold. With the threshold raised to $4$, the error-bar phase stopped after two rounds, for $896$ models in all, without changing the recovered interval. We adopt this threshold of $4$ for both reruns and return to the general point in Section~\ref{sec:discussion}.

\begin{figure*}[p]
    \centering
    \includegraphics[width=\textwidth]{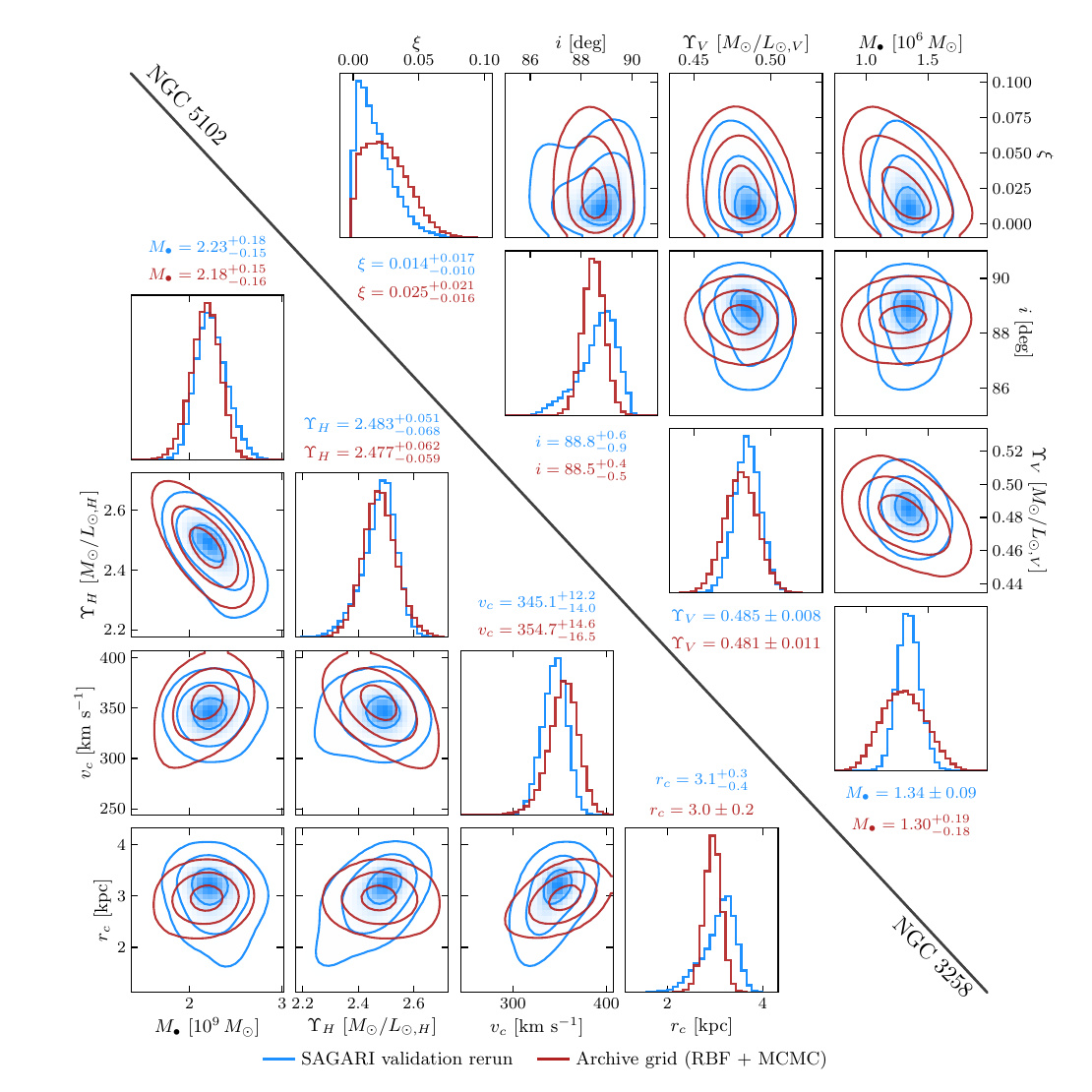}
    \caption{The posterior on the free parameters of NGC~5102 (upper-right triangle) and NGC~3258 (lower-left triangle) from the SAGARI rerun (blue) and from the published model grids (red). For NGC~5102, the red posterior is regenerated with the original analysis code (radial-basis-function interpolation of the grid $\chi^2$, sampled by MCMC). For NGC~3258, the published analysis instead reports $\Delta\chi^2$ thresholds on a smoothed grid (Section~\ref{sec:val_rerun}), with no posterior of its own to plot. The red posterior shown here for NGC~3258 is reconstructed by applying NGC~5102's interpolation-and-MCMC procedure to the NGC~3258 archive. This gives both galaxies the same comparison format. The two galaxies are separated by the diagonal line, each labeled on its own side. Each off-diagonal panel shows the $39\%$, $86\%$, and $99\%$ credible regions. Each on-diagonal panel shows the marginalized posterior, with its median and $16\%$--$84\%$ quantiles labeled in matching color above the panel for NGC~5102 and below it for NGC~3258. The two analyses agree closely on both black hole masses. Some individual parameters differ more, including a wider NGC~5102 inclination interval and modest shifts in $\xi$, $v_c$, and $r_c$, discussed in Section~\ref{sec:val_rerun}.}
    \label{fig:corner_combined}
\end{figure*}

    We derive the parameter constraints from the surrogate-marginalized posterior (Section~\ref{sec:posterior}), the same procedure used for the complete analysis of the benchmark (Section~\ref{sec:val_benchmark}). Table~\ref{tab:rerun} compares the recovered parameters with the published values. The recovered mass lies within the published $1\sigma$ interval, and its $16$--$84\%$ interval has a half-width of $7\%$ of $\Mbh$, compared with $14\%$ in the published analysis. The best model of the rerun has $\chi^2=1431.2$, lower than the best of the full published grid ($1439.75$). Figure~\ref{fig:corner_combined} compares the rerun with the published analysis for both galaxies.

    For NGC~3258, the rerun met the stopping rule after $640$ models, and the error-bar rounds stopped after a single further round ($768$ models in all). All four recovered values lie within the published $1\sigma$ intervals. This is a smaller saving than for NGC~5102 because the published NGC~3258 grid already covered a narrower box around the solution.

\begin{deluxetable}{llcc}[tb!]
\tabletypesize{\footnotesize}
\tablecaption{Reruns of published analyses \label{tab:rerun}}
\tablehead{\colhead{Galaxy} & \colhead{Parameter} & \colhead{SAGARI rerun} & \colhead{Published}}
\startdata
NGC~5102 & Models                 & $896$ & $32036$ \\
         & $\Mbh$ [$10^6\,\Msun$] & $1.34\pm0.10$ & $1.30^{+0.19}_{-0.18}$ \\
         & $\Upsilon_V$           & $0.485\pm0.009$ & $0.481\pm0.011$ \\
         & $\xi$                  & $0.015^{+0.019}_{-0.011}$ & $0.025^{+0.021}_{-0.016}$ \\
         & $i$ [deg]              & $88.7^{+0.7}_{-1.3}$ & $88.5^{+0.4}_{-0.5}$ \\
NGC~3258 & Models                 & $768$ & $9132$ \\
         & $\Mbh$ [$10^9\,\Msun$] & $2.24^{+0.19}_{-0.17}$ & $2.2\pm0.2$ \\
         & $\Upsilon_H$           & $2.48^{+0.06}_{-0.07}$ & $2.5\pm0.1$ \\
         & $v_c$ [\kms]           & $345^{+13}_{-15}$ & $353.5\pm16.4$ \\
         & $r_c$ [\kpc]           & $3.14^{+0.30}_{-0.46}$ & $3.3\pm0.45$ \\
\enddata
\tablecomments{Central values are posterior medians, except the published NGC~3258 values, which are best-fit values with no posterior of their own (Section~\ref{sec:val_rerun}). SAGARI uncertainties are the $16$--$84\%$ intervals of the surrogate-marginalized posterior (Section~\ref{sec:posterior}). Published uncertainties are the reported $1\sigma$ intervals. The stellar mass-to-light ratios are in the $V$ band for NGC~5102 and the $H$ band for NGC~3258.}
\end{deluxetable}

    One important difference between the analyses is how they treat the scatter in $\chi^2$. The published analysis of NGC~5102 sampled a posterior on a radial-basis-function interpolation of the grid $\chi^2$, with a small, fixed smoothing parameter that is not adapted to the data and leaves most of the grid's point-to-point scatter in place. For NGC~3258, \citet{Waters2024} smoothed the $\chi^2$ of the grid with a scatter of about $4$, estimated from closely spaced models, and took the interval where the smoothed $\chi^2$ lay within $\Delta\chi^2=1$ of its minimum. SAGARI fits the scatter to the models, and the GP fitted to the full archives gives $\hat{\sigma}_{\chi^2}=10.6$ for NGC~5102 and $8$ for NGC~3258. A surface that keeps part of the scatter has dips wherever the smooth $\chi^2$ lies within a few times the scatter of its minimum. Because this scatter is several times larger than the $\Delta\chi^2=1$ that sets a $1\sigma$ interval, these dips can spread posterior weight, or the region within $\Delta\chi^2=1$, over a wider range of $\Mbh$. On the benchmark, the median interval width among the trials that ended in the deeper basin matched the true width or was slightly larger (Section~\ref{sec:val_benchmark}). For NGC~5102 and NGC~3258, the published intervals may therefore be conservative.

    The different treatment of scatter may also explain the shift in $\xi$ for NGC~5102 (Table~\ref{tab:rerun}). The best fit of $\xi$ lies at $\xi=0$, the edge of the search box set by the requirement that $\xi$ not be negative. In the published grid, near this best fit, the individual model $\chi^2$ values rise away from $\xi=0$ but dip to a local low point between approximately $\xi=0.02$ and $0.05$ before resuming their rise. This wiggle is about $13$ in $\Delta\chi^2$, comparable to $\hat{\sigma}_{\chi^2}$. This is consistent with scatter around a smooth, rising surface. The published posterior, sampled from an interpolation that does not remove this scatter, may give additional weight to this feature, whose location in $\xi$ is close to the published median. SAGARI's GP can discount an isolated feature of this size as scatter, and its posterior stays closer to the edge of the box.

    NGC~5102's rerun and archive posteriors also differ modestly in $\Mbh$ (Table~\ref{tab:rerun}). The published grid includes $i=90^\circ$, the upper edge of the search box, as one of its regular grid values. About an eighth of its models sit at that single value, with $\chi^2$ there close to the grid's overall minimum. The rerun's adaptive search visits that edge far less often. Because $i$ and $\Mbh$ are correlated, this uneven coverage near the inclination boundary may affect the archive's radial-basis-function interpolation there and, through that correlation, the marginalized mass.

    NGC~3258's rerun and archive posteriors also differ modestly in $v_c$ and $r_c$ (Figure~\ref{fig:corner_combined}), each within about one combined standard deviation of the other. These two parameters set the halo's asymptotic circular velocity and core radius (Equations~\ref{eq:halopot} and \ref{eq:halorho}). Over the radii the kinematic data cover, many combinations of $v_c$ and $r_c$ give a similar enclosed mass, producing a near-degenerate ridge in the $\chi^2$ surface. This ridge appears in Figure~\ref{fig:corner_combined} as the tilted correlation between the two parameters. The published grid samples the ridge far more densely near its own minimum than away from it, where it is less tightly constrained, while the rerun's adaptive search covers it more evenly. This difference in coverage can affect how well each analysis's fitted surface represents the less-constrained part of the ridge. The resulting differences in the fitted surfaces may shift the marginalized medians of $v_c$ and $r_c$ in opposite directions, even though both analyses agree closely on the ridge's shape and extent.

    These comparisons concern only the formal, statistical uncertainty of the fit under one fixed mass model. \citet{YantovskiBarth2026} raise a separate issue: for black hole masses from gas-kinematic modeling, different physically plausible choices of the stellar light profile shifted the inferred mass by several times the formal statistical uncertainty of any single choice. The uncertainties we quote, like the published ones they refine, do not include this kind of model-choice systematic.

\section{Discussion} \label{sec:discussion}

    The two validation tests assess different aspects of SAGARI. The benchmark tests whether the search can discover a narrow minimum next to a broader one and locate it accurately. It also compares the resulting interval widths and median offsets with a known solution under the conditions of a synthetic surface (Section~\ref{sec:val_benchmark}). In the galaxy reruns, SAGARI chooses its own models on the real $\chi^2$ surface and tests consistency with published measurements under the adopted dynamical mass models (Section~\ref{sec:val_rerun}). Agreement with the published masses supports the practical value of the search.

    The reruns show why the model counts of SAGARI and a grid need not scale together (Section~\ref{sec:val_rerun}). The number of models that SAGARI needs is set mainly by the $\chi^2$ surface, through the number of rounds that the monitored ranges take to settle and the number of models needed to map the region near the minimum. The size of a grid is set by its search box and its spacing. SAGARI needed $36$ times fewer models than the published $32036$-model grid for NGC~5102, and $12$ times fewer than the published $9132$-model grid for NGC~3258 (Section~\ref{sec:val_rerun}). We expect the advantage over grids to grow with the number of free parameters, because a grid of $n$ values per parameter grows as $n^d$, while SAGARI concentrates its models near the minimum. All of our validation tests use four free parameters. The next step is to test SAGARI with more, for example by combining a free inclination with the halo parameters $v_c$ and $r_c$, or by adding a radial gradient in the stellar mass-to-light ratio or a triaxial potential.

    On the benchmark, SAGARI also gave better answers than the nested grid with the same number of models (Section~\ref{sec:val_benchmark}), an advantage that does not depend on the cost of each model. A faster orbit code, such as the GPU implementation of \citet{Zhang2026}, reduces the cost of each model, but a nested grid run with that code would still miss a narrow minimum that its coarse grid does not sample. Fast models also make direct MCMC sampling of the $\chi^2$ surface possible, but the scatter remains. A sampler that treats each $\chi^2$ as exact can remain at models that scatter low, and \citet{Zhang2026} account for the scatter by rescaling their likelihood empirically. A faster code can be combined with a search that needs fewer models, and a search that models the scatter is useful even when each model is inexpensive.

    The benchmark also shows that a search on a noisy $\chi^2$ surface should fit the scatter explicitly and should draw its exploration models from a design that can be extended, such as a Sobol sequence (Section~\ref{sec:val_benchmark}). Continued exploration gives the search additional opportunities to discover a narrow basin missed by the initial design. Stable monitored ranges show that the estimated parameter ranges have stopped changing appreciably. They do not establish that every relevant basin has been found. In the complete-analysis benchmark, approximately $4\%$ of trials at $\sigma\approx50$ and $2\%$ at $\sigma=10$ ended in the broad, shallower basin despite meeting the stopping rule (Table~\ref{tab:coverage}). When a competing solution is a realistic concern, we recommend repeating the search from an independent seed or increasing the exploration share (Section~\ref{sec:exploration}).

    Three of our results point to ways of improving the method. First, the surrogate assumes that the scatter is the same everywhere, while in a real analysis it can be larger away from the minimum than near it. A GP whose noise level varies across the search box \citep{Goldberg1998} could describe this. Second, the scatter of neighboring models can be partly correlated, while the surrogate treats it as independent. A kernel with an additional short-range component could describe this correlation. Third, the threshold of the error-bar stopping rule is fixed in units of $\chi^2$, and large model-to-model scatter can make it difficult to reach within a practical model budget (Section~\ref{sec:errorbar_rounds}). A rule that accounts for the size of the scatter would stop these rounds more reliably.

    Finally, because SAGARI needs only the parameters and $\chi^2$ of each model, the same approach applies to other expensive models whose $\chi^2$ scatters between neighboring models. Examples include triaxial orbit-superposition models \citep{Quenneville2022, Thater2022} and made-to-measure models \citep{Syer&Tremaine1996}, whose $\chi^2$ is also computed from a finite set of orbits or particles.

\section{Summary} \label{sec:summary}

    In this work, we presented SAGARI, an adaptive method for choosing the models of a Schwarzschild orbit-superposition analysis. Because SAGARI needs only the parameters and $\chi^2$ of each model, it can be used with any modeling code. SAGARI replaces the nested grid with a sequence of rounds. It begins with a space-filling Sobol design and chooses later models by Expected Improvement under a Gaussian-process surrogate that includes an explicit term for the model-to-model scatter in $\chi^2$. It also keeps new models out of regions where models fail and continues to explore the whole parameter space in every round. The search stops when smoothed parameter ranges stop changing, and it ends with error-bar rounds that test the surrogate on models it has not seen.

    We validated SAGARI first on a noisy two-basin benchmark. After all $896$ models, SAGARI, the basic search, and the Sobol sequence alone all found the deeper basin in about $97\%$ of $1000$ trials, but SAGARI found it sooner than the Sobol sequence alone. It also located that minimum two to four times more accurately than either. A nested grid of $896$ models found the deeper basin in only $5\%$ of the trials, and a search without the noise term in only $18\%$. A search with Latin hypercubes in place of the Sobol sequence found the deeper basin less often at every number of models. In a test of the complete analysis, among the trials that ended in the deeper basin, the median width of the reported interval for $\Mbh$ matched the true width at $\sigma=10$. It was $15\%$ larger at $\sigma\approx50$. We then repeated the published analyses of NGC~5102 and NGC~3258 with SAGARI, computing every model anew. It recovered the published black hole mass of both galaxies, using $36$ times fewer models than the original grid-based analysis for NGC~5102 and $12$ times fewer for NGC~3258.

    SAGARI is released as an open-source Python package \citep{sagari} and has since been applied to real galaxies in papers in preparation, including the first dynamical black hole mass measurement in M86 (Waters \& G\"ultekin, in prep.) and a measurement in NGC~4751 in which the sphere of influence of the black hole is resolved \citep{Waters2027}.

\section*{Acknowledgments}

    This material is based upon work supported by the National Science Foundation under Grant No.~2607948. This research was supported in part through computational resources and services provided by Advanced Research Computing at the University of Michigan, Ann Arbor.

    We acknowledge the use of a large language model, Claude Sonnet 5.5 (Anthropic), in the preparation of this work, for editing and drafting parts of the manuscript text and for help in developing and testing analysis code. The authors directed this use, reviewed and verified the accuracy of all text, code, and results produced with it, and take full responsibility for the content of this paper.

\software{SAGARI \citep{sagari},
          Astropy \citep{astropy2018, astropy2022, astropy2013},
          NumPy \citep{numpy2020},
          SciPy \citep{scipy2020},
          scikit-learn \citep{sklearn2011},
          pandas \citep{McKinney2010, pandas_zenodo},
          Python \citep{Oliphant2007},
          emcee \citep{emcee},
          Matplotlib \citep{Hunter2007},
          corner.py \citep{cornerpy}.}

\appendix

\section{Definition of the Two-basin Benchmark} \label{app:benchmark}
\restartappendixnumbering

    In this appendix, we define the synthetic $\chi^2$ surface used in Section~\ref{sec:val_benchmark}. The benchmark replaces the orbit-superposition model with an analytic $\chi^2$ over a four-parameter search box drawn from the pilot search, an earlier, exploratory Schwarzschild search of a real early-type galaxy, using a search box that preceded its analysis (Waters \& G\"ultekin, in prep.). This box is $\Upsilon\in[1,15]$ and $v_c\in[0,500]\,\kms$ on linear axes, and $\Mbh\in[3\times10^7,5\times10^9]\,\Msun$ and $r_c\in[0.05,20]\,\kpc$ on logarithmic axes, in the units the pilot search used. The centers of the broad and narrow basins are at $(\Upsilon,\Mbh,v_c,r_c)=(9.3,\,1.5\times10^8\,\Msun,\,60\,\kms,\,2.0\,\kpc)$ and $(3.7,\,8\times10^8\,\Msun,\,350\,\kms,\,0.3\,\kpc)$, respectively, with positions $\boldsymbol{u}_B$ and $\boldsymbol{u}_N$ in the unit cube (Equation~(\ref{eq:unitmap})). We write $u_\Upsilon$, $u_M$, $u_v$, and $u_r$ for the unit-cube coordinates of $\Upsilon$, $\Mbh$, $v_c$, and $r_c$. The noise-free surface is then
\begin{equation}
    f(\boldsymbol{u}) = \min\!\left(1050 + 35\,q_B,\;1000 + 35\,q_N\right),
    \qquad
    q_B = \sum_j \left(\frac{u_j-u_{B,j}}{w_{B,j}}\right)^2,
    \label{eq:bench}
\end{equation}
    which describes a broad basin with widths $w_B=(0.06, 0.25, 0.40, 1.00)$ in the order $(\Upsilon,\Mbh,v_c,r_c)$, and a narrow basin, deeper by $50$, with
\begin{equation}
    q_N = \tfrac{1}{2}\left(\delta_\Upsilon+\delta_v\right)^2 + \tfrac{1}{50}\left(\delta_\Upsilon-\delta_v\right)^2
          + \left(\frac{u_M-u_{N,M}}{0.15}\right)^2 + \left(\frac{u_r-u_{N,r}}{0.08}\right)^2,
    \label{eq:benchN}
\end{equation}
    where $\delta_\Upsilon=(u_\Upsilon-u_{N,\Upsilon})/0.035$ and $\delta_v=(u_v-u_{N,v})/0.05$. The narrow basin is tilted along the $\Upsilon$--$v_c$ trade-off, along which it is five times wider. Each evaluation adds Gaussian scatter with $\sigma\approx50$ (Section~\ref{sec:val_benchmark}). The surface reproduces the median $\Delta\chi^2$ of the pilot search over its search box ($\approx610$, compared with $\approx640$). It also reproduces the fraction of the search box near the broad minimum, with $7.9\%$ within $\Delta\chi^2=100$ of it, compared with $7.3\%$ within $100$ of the best model of the pilot search. A $256$-point Sobol design is expected to hit its narrow basin about once ($0.42\%$ of the search box is within $100$ of it).

    In the variant with a failure region, the $15\%$ of the search box with $u_\Upsilon>0.7$ and $u_v>0.5$, where stars and halo together far exceed the observed mass, has $6\times10^4\,[1+2(u_v-0.5)/0.5]$ added to its $\chi^2$, and $15\%$ of the models there fail.

    The Latin hypercubes of Section~\ref{sec:val_benchmark} are drawn with \texttt{SciPy} \citep{scipy2020}, with each point placed at random within its cell. In the method without a noise term, the nugget is fixed at $10^{-8}$ of the variance of the training values, and the feasibility GP keeps its noise term. The nested grid of Section~\ref{sec:val_benchmark} uses the centers of four equal cells per parameter. Its first grid covers the search box, and each later grid covers half the extent of the previous one, centered on the lowest-$\chi^2$ model so far. Each later grid is run in two halves of $128$ models, split like the two colors of a checkerboard so that each half spans the whole grid. The total of $896$ models includes the initial grid, two complete finer grids, and the first half of a third.

    Near the narrow minimum, $f$ depends on $u_M$ only through the third term of Equation~(\ref{eq:benchN}), giving a locally Gaussian posterior, $p\propto\exp(-f/2)$, in $\log\Mbh$ with a standard deviation of $0.15/\sqrt{35}$ in $u_M$. Because the $\Mbh$ axis spans $2.22$~dex, this is $0.056$~dex. The broad basin contributes negligibly.

    The basic search uses (1) a squared-exponential kernel, (2) no training window, (3) $15\%$ exploration, (4) the lowest $\chi^2$ of all models as the incumbent, (5) only uniform candidates, (6) no minimum separation or checking of isolated models, and (7) a fixed candidate pool. It keeps the feasibility weighting of Section~\ref{sec:feasibility}. The benchmark code is released with SAGARI.

\nocite{WatersGultekin2027}
\bibliographystyle{aasjournalv7}
\bibliography{references}

@ARTICLE{Kormendy&Ho2013,
       author = {{Kormendy}, John and {Ho}, Luis C.},
        title = "{Coevolution (Or Not) of Supermassive Black Holes and Host Galaxies}",
      journal = {\araa},
         year = 2013,
        month = aug,
       volume = {51},
       number = {1},
        pages = {511-653},
          doi = {10.1146/annurev-astro-082708-101811},
archivePrefix = {arXiv},
       eprint = {1304.7762},
 primaryClass = {astro-ph.CO},
       adsurl = {https://ui.adsabs.harvard.edu/abs/2013ARA&A..51..511K}
}

@ARTICLE{Ferrarese2000,
       author = {{Ferrarese}, Laura and {Merritt}, David},
        title = "{A Fundamental Relation between Supermassive Black Holes and Their Host Galaxies}",
      journal = {\apjl},
         year = 2000,
        month = aug,
       volume = {539},
       number = {1},
        pages = {L9-L12},
          doi = {10.1086/312838},
archivePrefix = {arXiv},
       eprint = {astro-ph/0006053},
 primaryClass = {astro-ph},
       adsurl = {https://ui.adsabs.harvard.edu/abs/2000ApJ...539L...9F}
}

@ARTICLE{Gebhardt2000,
       author = {{Gebhardt}, Karl and {Bender}, Ralf and {Bower}, Gary and {Dressler}, Alan and {Faber}, S.~M. and {Filippenko}, Alexei V. and {Green}, Richard and {Grillmair}, Carl and {Ho}, Luis C. and {Kormendy}, John and {Lauer}, Tod R. and {Magorrian}, John and {Pinkney}, Jason and {Richstone}, Douglas and {Tremaine}, Scott},
        title = "{A Relationship between Nuclear Black Hole Mass and Galaxy Velocity Dispersion}",
      journal = {\apjl},
         year = 2000,
        month = aug,
       volume = {539},
       number = {1},
        pages = {L13-L16},
          doi = {10.1086/312840},
archivePrefix = {arXiv},
       eprint = {astro-ph/0006289},
 primaryClass = {astro-ph},
       adsurl = {https://ui.adsabs.harvard.edu/abs/2000ApJ...539L..13G}
}

@ARTICLE{Saglia2016,
       author = {{Saglia}, R.~P. and {Opitsch}, M. and {Erwin}, P. and {Thomas}, J. and {Beifiori}, A. and {Fabricius}, M. and {Mazzalay}, X. and {Nowak}, N. and {Rusli}, S.~P. and {Bender}, R.},
        title = "{The SINFONI Black Hole Survey: The Black Hole Fundamental Plane Revisited and the Paths of (Co)evolution of Supermassive Black Holes and Bulges}",
      journal = {\apj},
         year = 2016,
        month = feb,
       volume = {818},
       number = {1},
          eid = {47},
        pages = {47},
          doi = {10.3847/0004-637X/818/1/47},
archivePrefix = {arXiv},
       eprint = {1601.00974},
 primaryClass = {astro-ph.GA},
       adsurl = {https://ui.adsabs.harvard.edu/abs/2016ApJ...818...47S}
}

@ARTICLE{Macchetto1997,
       author = {{Macchetto}, F. and {Marconi}, A. and {Axon}, D.~J. and {Capetti}, A. and {Sparks}, W. and {Crane}, P.},
        title = "{The Supermassive Black Hole of M87 and the Kinematics of Its Associated Gaseous Disk}",
      journal = {\apj},
         year = 1997,
        month = nov,
       volume = {489},
       number = {2},
        pages = {579-600},
          doi = {10.1086/304823},
archivePrefix = {arXiv},
       eprint = {astro-ph/9706252},
 primaryClass = {astro-ph},
       adsurl = {https://ui.adsabs.harvard.edu/abs/1997ApJ...489..579M}
}

@ARTICLE{Peterson2004,
       author = {{Peterson}, B.~M. and {Ferrarese}, L. and {Gilbert}, K.~M. and {Kaspi}, S. and {Malkan}, M.~A. and {Maoz}, D. and {Merritt}, D. and {Netzer}, H. and {Onken}, C.~A. and {Pogge}, R.~W. and {Vestergaard}, M. and {Wandel}, A.},
        title = "{Central Masses and Broad-Line Region Sizes of Active Galactic Nuclei. II. A Homogeneous Analysis of a Large Reverberation-Mapping Database}",
      journal = {\apj},
         year = 2004,
        month = oct,
       volume = {613},
       number = {2},
        pages = {682-699},
          doi = {10.1086/423269},
archivePrefix = {arXiv},
       eprint = {astro-ph/0407299},
 primaryClass = {astro-ph},
       adsurl = {https://ui.adsabs.harvard.edu/abs/2004ApJ...613..682P}
}

@ARTICLE{Gebhardt2011,
       author = {{Gebhardt}, Karl and {Adams}, Joshua and {Richstone}, Douglas and {Lauer}, Tod R. and {Faber}, S.~M. and {G{\"u}ltekin}, Kayhan and {Murphy}, Jeremy and {Tremaine}, Scott},
        title = "{The Black Hole Mass in M87 from Gemini/NIFS Adaptive Optics Observations}",
      journal = {\apj},
         year = 2011,
        month = mar,
       volume = {729},
       number = {2},
          eid = {119},
        pages = {119},
          doi = {10.1088/0004-637X/729/2/119},
archivePrefix = {arXiv},
       eprint = {1101.1954},
 primaryClass = {astro-ph.CO},
       adsurl = {https://ui.adsabs.harvard.edu/abs/2011ApJ...729..119G}
}

@ARTICLE{Bentz2010,
       author = {{Bentz}, Misty C. and {Walsh}, Jonelle L. and {Barth}, Aaron J. and {Yoshii}, Yuzuru and {Woo}, Jong-Hak and {Wang}, Xiaofeng and {Treu}, Tommaso and {Thornton}, Carol E. and {Street}, Rachel A. and {Steele}, Thea N. and {Silverman}, Jeffrey M. and {Serduke}, Frank J.~D. and {Sakata}, Yu and {Minezaki}, Takeo and {Malkan}, Matthew A. and {Li}, Weidong and {Lee}, Nicholas and {Hiner}, Kyle D. and {Hidas}, Marton G. and {Greene}, Jenny E. and {Gates}, Elinor L. and {Ganeshalingam}, Mohan and {Filippenko}, Alexei V. and {Canalizo}, Gabriela and {Bennert}, Vardha Nicola and {Baliber}, Nairn},
        title = "{The Lick AGN Monitoring Project: Reverberation Mapping of Optical Hydrogen and Helium Recombination Lines}",
      journal = {\apj},
         year = 2010,
        month = jun,
       volume = {716},
       number = {2},
        pages = {993-1011},
          doi = {10.1088/0004-637X/716/2/993},
archivePrefix = {arXiv},
       eprint = {1004.2922},
 primaryClass = {astro-ph.CO},
       adsurl = {https://ui.adsabs.harvard.edu/abs/2010ApJ...716..993B}
}

@ARTICLE{Gultekin2019,
       author = {{G{\"u}ltekin}, Kayhan and {King}, Ashley L. and {Cackett}, Edward M. and {Nyland}, Kristina and {Miller}, Jon M. and {Di Matteo}, Tiziana and {Markoff}, Sera and {Rupen}, Michael P.},
        title = "{The Fundamental Plane of Black Hole Accretion and Its Use as a Black Hole-Mass Estimator}",
      journal = {\apj},
         year = 2019,
        month = jan,
       volume = {871},
       number = {1},
          eid = {80},
        pages = {80},
          doi = {10.3847/1538-4357/aaf6b9},
archivePrefix = {arXiv},
       eprint = {1901.02530},
 primaryClass = {astro-ph.HE},
       adsurl = {https://ui.adsabs.harvard.edu/abs/2019ApJ...871...80G}
}

@ARTICLE{vanderMarel1998,
       author = {{van der Marel}, Roeland P. and {Cretton}, N. and {de Zeeuw}, P. Tim and {Rix}, Hans-Walter},
        title = "{Improved Evidence for a Black Hole in M32 from HST/FOS Spectra. II. Axisymmetric Dynamical Models}",
      journal = {\apj},
         year = 1998,
        month = jan,
       volume = {493},
       number = {2},
        pages = {613-631},
          doi = {10.1086/305147},
archivePrefix = {arXiv},
       eprint = {astro-ph/9705081},
 primaryClass = {astro-ph},
       adsurl = {https://ui.adsabs.harvard.edu/abs/1998ApJ...493..613V}
}

@ARTICLE{Schwarzschild1979,
       author = {{Schwarzschild}, M.},
        title = "{A numerical model for a triaxial stellar system in dynamical equilibrium.}",
      journal = {\apj},
         year = 1979,
        month = aug,
       volume = {232},
        pages = {236-247},
          doi = {10.1086/157282},
       adsurl = {https://ui.adsabs.harvard.edu/abs/1979ApJ...232..236S}
}

@ARTICLE{Rusli2013,
       author = {{Rusli}, S.~P. and {Erwin}, P. and {Saglia}, R.~P. and {Thomas}, J. and {Fabricius}, M. and {Bender}, R. and {Nowak}, N.},
        title = "{Depleted Galaxy Cores and Dynamical Black Hole Masses}",
      journal = {\aj},
         year = 2013,
        month = dec,
       volume = {146},
       number = {6},
          eid = {160},
        pages = {160},
          doi = {10.1088/0004-6256/146/6/160},
archivePrefix = {arXiv},
       eprint = {1310.5310},
 primaryClass = {astro-ph.CO},
       adsurl = {https://ui.adsabs.harvard.edu/abs/2013AJ....146..160R}
}

@ARTICLE{Liepold2023_M87MBH,
       author = {{Liepold}, Emily R. and {Ma}, Chung-Pei and {Walsh}, Jonelle L.},
        title = "{Keck Integral-field Spectroscopy of M87 Reveals an Intrinsically Triaxial Galaxy and a Revised Black Hole Mass}",
      journal = {\apjl},
         year = 2023,
       volume = {945},
        pages = {L35},
          doi = {10.3847/2041-8213/acbbcf},
archivePrefix = {arXiv},
       eprint = {2302.07884}
}

@ARTICLE{Cappellari2008,
       author = {{Cappellari}, M.},
        title = "{Measuring the mass distribution in galaxies with axisymmetric dynamical models with anisotropy}",
      journal = {\mnras},
         year = 2008,
       volume = {390},
        pages = {71-86},
          doi = {10.1111/j.1365-2966.2008.13754.x},
}

@ARTICLE{astropy2022,
       author = {{Astropy Collaboration} and {Price-Whelan}, Adrian M. and {Lim}, Pey Lian and {Earl}, Nicholas and {Starkman}, Nathaniel and {Bradley}, Larry and {Shupe}, David L. and {Patil}, Aarya A. and {Corrales}, Lia and {Brasseur}, C.~E. and {N{\"o}the}, Maximilian and {Donath}, Axel and {Tollerud}, Erik and {Morris}, Brett M. and {Ginsburg}, Adam and {Vaher}, Eero and {Weaver}, Benjamin A. and {Tocknell}, James and {Jamieson}, William and {van Kerkwijk}, Marten H. and {Robitaille}, Thomas P. and {Merry}, Bruce and {Bachetti}, Matteo and {G{\"u}nther}, H. Moritz and {Aldcroft}, Thomas L. and {Alvarado-Montes}, Jaime A. and {Archibald}, Anne M. and {B{\'o}di}, Attila and {Bapat}, Shreyas and {Barentsen}, Geert and {Baz{\'a}n}, Juanjo and {Biswas}, Manish and {Boquien}, M{\'e}d{\'e}ric and {Burke}, D.~J. and {Cara}, Daria and {Cara}, Mihai and {Conroy}, Kyle E. and {Conseil}, Simon and {Craig}, Matthew W. and {Cross}, Robert M. and {Cruz}, Kelle L. and {D'Eugenio}, Francesco and {Dencheva}, Nadia and {Devillepoix}, Hadrien A.~R. and {Dietrich}, J{\"o}rg P. and {Eigenbrot}, Arthur Davis and {Erben}, Thomas and {Ferreira}, Leonardo and {Foreman-Mackey}, Daniel and {Fox}, Ryan and {Freij}, Nabil and {Garg}, Suyog and {Geda}, Robel and {Glattly}, Lauren and {Gondhalekar}, Yash and {Gordon}, Karl D. and {Grant}, David and {Greenfield}, Perry and {Groener}, Austen M. and {Guest}, Steve and {Gurovich}, Sebastian and {Handberg}, Rasmus and {Hart}, Akeem and {Hatfield-Dodds}, Zac and {Homeier}, Derek and {Hosseinzadeh}, Griffin and {Jenness}, Tim and {Jones}, Craig K. and {Joseph}, Prajwel and {Kalmbach}, J. Bryce and {Karamehmetoglu}, Emir and {Ka{\l}uszy{\'n}ski}, Miko{\l}aj and {Kelley}, Michael S.~P. and {Kern}, Nicholas and {Kerzendorf}, Wolfgang E. and {Koch}, Eric W. and {Kulumani}, Shankar and {Lee}, Antony and {Ly}, Chun and {Ma}, Zhiyuan and {MacBride}, Conor and {Maljaars}, Jakob M. and {Muna}, Demitri and {Murphy}, N.~A. and {Norman}, Henrik and {O'Steen}, Richard and {Oman}, Kyle A. and {Pacifici}, Camilla and {Pascual}, Sergio and {Pascual-Granado}, J. and {Patil}, Rohit R. and {Perren}, Gabriel I. and {Pickering}, Timothy E. and {Rastogi}, Tanuj and {Roulston}, Benjamin R. and {Ryan}, Daniel F. and {Rykoff}, Eli S. and {Sabater}, Jose and {Sakurikar}, Parikshit and {Salgado}, Jes{\'u}s and {Sanghi}, Aniket and {Saunders}, Nicholas and {Savchenko}, Volodymyr and {Schwardt}, Ludwig and {Seifert-Eckert}, Michael and {Shih}, Albert Y. and {Jain}, Anany Shrey and {Shukla}, Gyanendra and {Sick}, Jonathan and {Simpson}, Chris and {Singanamalla}, Sudheesh and {Singer}, Leo P. and {Singhal}, Jaladh and {Sinha}, Manodeep and {Sip{\H{o}}cz}, Brigitta M. and {Spitler}, Lee R. and {Stansby}, David and {Streicher}, Ole and {{\v{S}}umak}, Jani and {Swinbank}, John D. and {Taranu}, Dan S. and {Tewary}, Nikita and {Tremblay}, Grant R. and {de Val-Borro}, Miguel and {Van Kooten}, Samuel J. and {Vasovi{\'c}}, Zlatan and {Verma}, Shresth and {de Miranda Cardoso}, Jos{\'e} Vin{\'\i}cius and {Williams}, Peter K.~G. and {Wilson}, Tom J. and {Winkel}, Benjamin and {Wood-Vasey}, W.~M. and {Xue}, Rui and {Yoachim}, Peter and {Zhang}, Chen and {Zonca}, Andrea and {Astropy Project Contributors}},
        title = "{The Astropy Project: Sustaining and Growing a Community-oriented Open-source Project and the Latest Major Release (v5.0) of the Core Package}",
      journal = {\apj},
         year = 2022,
        month = aug,
       volume = {935},
       number = {2},
          eid = {167},
        pages = {167},
          doi = {10.3847/1538-4357/ac7c74},
archivePrefix = {arXiv},
       eprint = {2206.14220},
 primaryClass = {astro-ph.IM},
       adsurl = {https://ui.adsabs.harvard.edu/abs/2022ApJ...935..167A}
}

@ARTICLE{astropy2018,
       author = {{Astropy Collaboration} and {Price-Whelan}, A.~M. and {Sip{\H{o}}cz}, B.~M. and {G{\"u}nther}, H.~M. and {Lim}, P.~L. and {Crawford}, S.~M. and {Conseil}, S. and {Shupe}, D.~L. and {Craig}, M.~W. and {Dencheva}, N. and {Ginsburg}, A. and {VanderPlas}, J.~T. and {Bradley}, L.~D. and {P{\'e}rez-Su{\'a}rez}, D. and {de Val-Borro}, M. and {Aldcroft}, T.~L. and {Cruz}, K.~L. and {Robitaille}, T.~P. and {Tollerud}, E.~J. and {Ardelean}, C. and {Babej}, T. and {Bach}, Y.~P. and {Bachetti}, M. and {Bakanov}, A.~V. and {Bamford}, S.~P. and {Barentsen}, G. and {Barmby}, P. and {Baumbach}, A. and {Berry}, K.~L. and {Biscani}, F. and {Boquien}, M. and {Bostroem}, K.~A. and {Bouma}, L.~G. and {Brammer}, G.~B. and {Bray}, E.~M. and {Breytenbach}, H. and {Buddelmeijer}, H. and {Burke}, D.~J. and {Calderone}, G. and {Cano Rodr{\'\i}guez}, J.~L. and {Cara}, M. and {Cardoso}, J.~V.~M. and {Cheedella}, S. and {Copin}, Y. and {Corrales}, L. and {Crichton}, D. and {D'Avella}, D. and {Deil}, C. and {Depagne}, {\'E}. and {Dietrich}, J.~P. and {Donath}, A. and {Droettboom}, M. and {Earl}, N. and {Erben}, T. and {Fabbro}, S. and {Ferreira}, L.~A. and {Finethy}, T. and {Fox}, R.~T. and {Garrison}, L.~H. and {Gibbons}, S.~L.~J. and {Goldstein}, D.~A. and {Gommers}, R. and {Greco}, J.~P. and {Greenfield}, P. and {Groener}, A.~M. and {Grollier}, F. and {Hagen}, A. and {Hirst}, P. and {Homeier}, D. and {Horton}, A.~J. and {Hosseinzadeh}, G. and {Hu}, L. and {Hunkeler}, J.~S. and {Ivezi{\'c}}, {\v{Z}}. and {Jain}, A. and {Jenness}, T. and {Kanarek}, G. and {Kendrew}, S. and {Kern}, N.~S. and {Kerzendorf}, W.~E. and {Khvalko}, A. and {King}, J. and {Kirkby}, D. and {Kulkarni}, A.~M. and {Kumar}, A. and {Lee}, A. and {Lenz}, D. and {Littlefair}, S.~P. and {Ma}, Z. and {Macleod}, D.~M. and {Mastropietro}, M. and {McCully}, C. and {Montagnac}, S. and {Morris}, B.~M. and {Mueller}, M. and {Mumford}, S.~J. and {Muna}, D. and {Murphy}, N.~A. and {Nelson}, S. and {Nguyen}, G.~H. and {Ninan}, J.~P. and {N{\"o}the}, M. and {Ogaz}, S. and {Oh}, S. and {Parejko}, J.~K. and {Parley}, N. and {Pascual}, S. and {Patil}, R. and {Patil}, A.~A. and {Plunkett}, A.~L. and {Prochaska}, J.~X. and {Rastogi}, T. and {Reddy Janga}, V. and {Sabater}, J. and {Sakurikar}, P. and {Seifert}, M. and {Sherbert}, L.~E. and {Sherwood-Taylor}, H. and {Shih}, A.~Y. and {Sick}, J. and {Silbiger}, M.~T. and {Singanamalla}, S. and {Singer}, L.~P. and {Sladen}, P.~H. and {Sooley}, K.~A. and {Sornarajah}, S. and {Streicher}, O. and {Teuben}, P. and {Thomas}, S.~W. and {Tremblay}, G.~R. and {Turner}, J.~E.~H. and {Terr{\'o}n}, V. and {van Kerkwijk}, M.~H. and {de la Vega}, A. and {Watkins}, L.~L. and {Weaver}, B.~A. and {Whitmore}, J.~B. and {Woillez}, J. and {Zabalza}, V. and {Astropy Contributors}},
        title = "{The Astropy Project: Building an Open-science Project and Status of the v2.0 Core Package}",
      journal = {\aj},
         year = 2018,
        month = sep,
       volume = {156},
       number = {3},
          eid = {123},
        pages = {123},
          doi = {10.3847/1538-3881/aabc4f},
archivePrefix = {arXiv},
       eprint = {1801.02634},
 primaryClass = {astro-ph.IM},
       adsurl = {https://ui.adsabs.harvard.edu/abs/2018AJ....156..123A}
}

@ARTICLE{astropy2013,
       author = {{Astropy Collaboration} and {Robitaille}, Thomas P. and
         {Tollerud}, Erik J. and {Greenfield}, Perry and {Droettboom}, Michael and
         {Bray}, Erik and {Aldcroft}, Tom and {Davis}, Matt and
         {Ginsburg}, Adam and {Price-Whelan}, Adrian M. and
         {Kerzendorf}, Wolfgang E. and {Conley}, Alexander and {Crighton}, Neil and
         {Barbary}, Kyle and {Muna}, Demitri and {Ferguson}, Henry and
         {Grollier}, Fr{\'e}d{\'e}ric and {Parikh}, Madhura M. and
         {Nair}, Prasanth H. and {Unther}, Hans M. and {Deil}, Christoph and
         {Woillez}, Julien and {Conseil}, Simon and {Kramer}, Roban and
         {Turner}, James E.~H. and {Singer}, Leo and {Fox}, Ryan and
         {Weaver}, Benjamin A. and {Zabalza}, Victor and {Edwards}, Zachary I. and
         {Azalee Bostroem}, K. and {Burke}, D.~J. and {Casey}, Andrew R. and
         {Crawford}, Steven M. and {Dencheva}, Nadia and {Ely}, Justin and
         {Jenness}, Tim and {Labrie}, Kathleen and {Lim}, Pey Lian and
         {Pierfederici}, Francesco and {Pontzen}, Andrew and {Ptak}, Andy and
         {Refsdal}, Brian and {Servillat}, Mathieu and {Streicher}, Ole},
        title = "{Astropy: A community Python package for astronomy}",
      journal = {\aap},
         year = "2013",
        month = "Oct",
       volume = {558},
          eid = {A33},
        pages = {A33},
          doi = {10.1051/0004-6361/201322068},
archivePrefix = {arXiv},
       eprint = {1307.6212},
 primaryClass = {astro-ph.IM},
       adsurl = {https://ui.adsabs.harvard.edu/abs/2013A&A...558A..33A}
}

@ARTICLE{Oliphant2007,
       author = {{Oliphant}, Travis E.},
        title = "{Python for Scientific Computing}",
      journal = {Computing in Science and Engineering},
         year = 2007,
        month = jan,
       volume = {9},
       number = {3},
        pages = {10-20},
          doi = {10.1109/MCSE.2007.58},
       adsurl = {https://ui.adsabs.harvard.edu/abs/2007CSE.....9c..10O}
}

@ARTICLE{emcee,
       author = {{Foreman-Mackey}, Daniel and {Hogg}, David W. and {Lang}, Dustin and {Goodman}, Jonathan},
        title = "{emcee: The MCMC Hammer}",
      journal = {\pasp},
         year = 2013,
        month = mar,
       volume = {125},
       number = {925},
        pages = {306},
          doi = {10.1086/670067},
archivePrefix = {arXiv},
       eprint = {1202.3665},
 primaryClass = {astro-ph.IM},
       adsurl = {https://ui.adsabs.harvard.edu/abs/2013PASP..125..306F}
}

@ARTICLE{cornerpy,
       author = {{Foreman-Mackey}, Daniel},
        title = "{corner.py: Scatterplot matrices in Python}",
      journal = {Journal of Open Source Software},
         year = 2016,
        month = jun,
       volume = {1},
        pages = {24},
          doi = {10.21105/joss.00024},
       adsurl = {https://ui.adsabs.harvard.edu/abs/2016JOSS....1...24F}
}

@ARTICLE{Cappellari2020,
       author = {{Cappellari}, Michele},
        title = "{Efficient solution of the anisotropic spherically aligned axisymmetric Jeans equations of stellar hydrodynamics for galactic dynamics}",
      journal = {\mnras},
         year = 2020,
        month = apr,
       volume = {494},
       number = {4},
        pages = {4819-4837},
          doi = {10.1093/mnras/staa959}
}

@ARTICLE{Cretton1999,
       author = {{Cretton}, N. and {de Zeeuw}, P. Tim and {van der Marel}, Roeland P. and {Rix}, Hans-Walter},
        title = "{Axisymmetric Three-Integral Models for Galaxies}",
      journal = {\apjs},
         year = 1999,
        month = oct,
       volume = {124},
       number = {2},
        pages = {383-401},
          doi = {10.1086/313264}
}

@ARTICLE{deNicola2024,
       author = {{de Nicola}, Stefano and {Thomas}, Jens and {Saglia}, Roberto P and {Snigula}, Jan and {Kluge}, Matthias and {Bender}, Ralf},
        title = "{Triaxial Schwarzschild models of NGC 708: a 10-billion solar mass black hole in a low-dispersion galaxy with a Kroupa IMF}",
      journal = {\mnras},
         year = 2024,
        month = mar,
       volume = {530},
       number = {1},
        pages = {1035-1053},
          doi = {10.1093/mnras/stae806}
}

@ARTICLE{Gebhardt&Thomas2009,
       author = {{Gebhardt}, Karl and {Thomas}, Jens},
        title = "{THE BLACK HOLE MASS, STELLAR MASS-TO-LIGHT RATIO, AND DARK HALO IN M87}",
      journal = {\apj},
         year = 2009,
        month = jul,
       volume = {700},
       number = {2},
        pages = {1690-1701},
          doi = {10.1088/0004-637x/700/2/1690}
}

@ARTICLE{Gebhardt2003,
       author = {{Gebhardt}, Karl and {Richstone}, Douglas and {Tremaine}, Scott and {Lauer}, Tod R. and {Bender}, Ralf and {Bower}, Gary and {Dressler}, Alan and {Faber}, S. M. and {Filippenko}, Alexei V. and {Green}, Richard and {Grillmair}, Carl and {Ho}, Luis C. and {Kormendy}, John and {Magorrian}, John and {Pinkney}, Jason},
        title = "{Axisymmetric Dynamical Models of the Central Regions of Galaxies}",
      journal = {\apj},
         year = 2003,
        month = jan,
       volume = {583},
       number = {1},
        pages = {92-115},
          doi = {10.1086/345081}
}

@ARTICLE{Gultekin2024,
       author = {{G{\"u}ltekin}, Kayhan and {Gebhardt}, Karl and {Kormendy}, John and {Foord}, Adi and {Bender}, Ralf and {Lauer}, Tod R. and {Pinkney}, Jason and {Richstone}, Douglas O. and {Tremaine}, Scott},
        title = "{The Black Hole Mass and Photometric Components of NGC 4826}",
      journal = {\apj},
         year = 2024,
        month = oct,
       volume = {974},
       number = {1},
        pages = {16},
          doi = {10.3847/1538-4357/ad67dc}
}

@ARTICLE{Jones1998,
       author = {{Jones}, Donald R. and {Schonlau}, Matthias and {Welch}, William J.},
        title = "{Efficient Global Optimization of Expensive Black-Box Functions}",
      journal = {Journal of Global Optimization},
         year = 1998,
        month = dec,
       volume = {13},
       number = {4},
        pages = {455-492},
          doi = {10.1023/A:1008306431147}
}

@ARTICLE{Liepold2020,
       author = {{Liepold}, Emily R. and {Quenneville}, Matthew E. and {Ma}, Chung-Pei and {Walsh}, Jonelle L. and {McConnell}, Nicholas J. and {Greene}, Jenny E. and {Blakeslee}, John P.},
        title = "{The MASSIVE Survey. XV. A Stellar Dynamical Mass Measurement of the Supermassive Black Hole in Massive Elliptical Galaxy NGC 1453}",
      journal = {\apj},
         year = 2020,
        month = feb,
       volume = {891},
       number = {1},
        pages = {4},
          doi = {10.3847/1538-4357/ab6f71},
archivePrefix = {arXiv},
       eprint = {2001.08753}
}

@ARTICLE{Lipka&Thomas2021,
       author = {{Lipka}, Mathias and {Thomas}, Jens},
        title = "{A novel approach to optimize the regularization and evaluation of dynamical models using a model selection framework}",
      journal = {\mnras},
         year = 2021,
        month = apr,
       volume = {504},
       number = {3},
        pages = {4599-4625},
          doi = {10.1093/mnras/stab1092},
archivePrefix = {arXiv},
       eprint = {2104.10168}
}

@ARTICLE{Lujan2025,
       author = {{Lujan}, Nathaniel and {Gebhardt}, Karl and {Anantua}, Richard and {Chase}, Owen and {Debski}, Maya H. and {Finley}, Claire and {Gomez}, Loraine V. and {Gupta}, Om and {Lawson}, Alex J. and {Marron}, Izabella and {Martinez}, Zorayda and {Painter}, Connor A. and {Sklansky}, Yonatan and {West}, Hayley},
        title = "{Modeling the ``Dark-matter Dominated'' Dwarf Galaxy Segue 1 with a Supermassive Black Hole}",
      journal = {\apjl},
         year = 2025,
        month = oct,
       volume = {992},
       number = {2},
        pages = {L25},
          doi = {10.3847/2041-8213/ae0b4f}
}

@INPROCEEDINGS{Mockus1975,
       author = {{Mo{\v c}kus}, J.},
        title = "{On Bayesian Methods for Seeking the Extremum}",
    booktitle = {Optimization Techniques IFIP Technical Conference},
         year = 1975,
       editor = {{Marchuk}, G. I.},
        pages = {400-404},
       series = {Lecture Notes in Computer Science},
       volume = {27},
    publisher = {Springer},
      address = {Berlin, Heidelberg},
          doi = {10.1007/978-3-662-38527-2_55}
}

@ARTICLE{Neureiter2021,
       author = {{Neureiter}, B and {Thomas}, J and {Saglia}, R and {Bender}, R and {Finozzi}, F and {Krukau}, A and {Naab}, T and {Rantala}, A and {Frigo}, M},
        title = "{SMART: A new implementation of Schwarzschild's Orbit Superposition technique for triaxial galaxies and its application to an N-body merger simulation}",
      journal = {\mnras},
         year = 2021,
        month = jan,
       volume = {500},
       number = {1},
        pages = {1437-1465},
          doi = {10.1093/mnras/staa3014},
archivePrefix = {arXiv},
       eprint = {2009.08979}
}

@ARTICLE{Owen1998,
       author = {{Owen}, Art B.},
        title = "{Scrambling Sobol' and Niederreiter--Xing Points}",
      journal = {Journal of Complexity},
         year = 1998,
        month = dec,
       volume = {14},
       number = {4},
        pages = {466-489},
          doi = {10.1006/jcom.1998.0487}
}

@ARTICLE{Pilawa2022,
       author = {{Pilawa}, Jacob D. and {Liepold}, Emily R. and {Delgado Andrade}, Silvana C. and {Walsh}, Jonelle L. and {Ma}, Chung-Pei and {Quenneville}, Matthew E. and {Greene}, Jenny E. and {Blakeslee}, John P.},
        title = "{The MASSIVE Survey. XVII. A Triaxial Orbit-based Determination of the Black Hole Mass and Intrinsic Shape of Elliptical Galaxy NGC 2693}",
      journal = {\apj},
         year = 2022,
        month = apr,
       volume = {928},
       number = {2},
        pages = {178},
          doi = {10.3847/1538-4357/ac58fd},
archivePrefix = {arXiv},
       eprint = {2111.13699}
}

@ARTICLE{Pilawa2024,
       author = {{Pilawa}, Jacob and {Liepold}, Emily R. and {Ma}, Chung-Pei},
        title = "{TriOS Schwarzschild Orbit Modeling: Robustness of Parameter Inference for Masses and Shapes of Triaxial Galaxies with Supermassive Black Holes}",
      journal = {\apj},
         year = 2024,
        month = may,
       volume = {966},
       number = {2},
        pages = {205},
          doi = {10.3847/1538-4357/ad3935},
archivePrefix = {arXiv},
       eprint = {2403.07996}
}

@ARTICLE{Quenneville2022,
       author = {{Quenneville}, Matthew E. and {Liepold}, Emily R. and {Ma}, Chung-Pei},
        title = "{Triaxial Orbit-based Dynamical Modeling of Galaxies with Supermassive Black Holes and an Application to Massive Elliptical Galaxy NGC 1453}",
      journal = {\apj},
         year = 2022,
        month = feb,
       volume = {926},
       number = {1},
        pages = {30},
          doi = {10.3847/1538-4357/ac3e68},
archivePrefix = {arXiv},
       eprint = {2111.06904}
}

@BOOK{Rasmussen&Williams2006,
       author = {{Rasmussen}, Carl Edward and {Williams}, Christopher K. I.},
        title = "{Gaussian Processes for Machine Learning}",
    publisher = {MIT Press},
      address = {Cambridge, MA},
         year = 2006,
         isbn = {978-0-262-18253-9}
}

@ARTICLE{Richstone&Tremaine1988,
       author = {{Richstone}, Douglas O. and {Tremaine}, Scott},
        title = "{Maximum-entropy models of galaxies}",
      journal = {\apj},
         year = 1988,
        month = apr,
       volume = {327},
        pages = {82},
          doi = {10.1086/166171}
}

@ARTICLE{Shen&Gebhardt2010,
       author = {{Shen}, Juntai and {Gebhardt}, Karl},
        title = "{THE SUPERMASSIVE BLACK HOLE AND DARK MATTER HALO OF NGC 4649 (M60)}",
      journal = {\apj},
         year = 2010,
        month = feb,
       volume = {711},
       number = {1},
        pages = {484-494},
          doi = {10.1088/0004-637x/711/1/484}
}

@ARTICLE{Siopis2009,
       author = {{Siopis}, Christos and {Gebhardt}, Karl and {Lauer}, Tod R. and {Kormendy}, John and {Pinkney}, Jason and {Richstone}, Douglas and {Faber}, S. M. and {Tremaine}, Scott and {Aller}, M. C. and {Bender}, Ralf and {Bower}, Gary and {Dressler}, Alan and {Filippenko}, Alexei V. and {Green}, Richard and {Ho}, Luis C. and {Magorrian}, John},
        title = "{A STELLAR DYNAMICAL MEASUREMENT OF THE BLACK HOLE MASS IN THE MASER GALAXY NGC 4258}",
      journal = {\apj},
         year = 2009,
        month = mar,
       volume = {693},
       number = {1},
        pages = {946-969},
          doi = {10.1088/0004-637x/693/1/946}
}

@ARTICLE{Sobol1967,
       author = {{Sobol'}, I.~M.},
        title = "{On the distribution of points in a cube and the approximate evaluation of integrals}",
      journal = {USSR Computational Mathematics and Mathematical Physics},
         year = 1967,
        month = jan,
       volume = {7},
       number = {4},
        pages = {86-112},
          doi = {10.1016/0041-5553(67)90144-9}
}

@ARTICLE{Thater2022,
       author = {{Thater}, Sabine and {Jethwa}, Prashin and {Tahmasebzadeh}, Behzad and {Zhu}, Ling and {den Brok}, Mark and {Santucci}, Giulia and {Ding}, Yuchen and {Poci}, Adriano and {Lilley}, Edward and {Tim de Zeeuw}, P. and {Zocchi}, Alice and {Maindl}, Thomas I. and {Rigamonti}, Fabio and {Yang}, Meng and {Fahrion}, Katja and {van de Ven}, Glenn},
        title = "{Testing the robustness of DYNAMITE triaxial Schwarzschild modelling: The effects of correcting the orbit mirroring}",
      journal = {\aap},
         year = 2022,
        month = nov,
       volume = {667},
        pages = {A51},
          doi = {10.1051/0004-6361/202243926},
archivePrefix = {arXiv},
       eprint = {2205.04165}
}

@ARTICLE{Thater2026,
       author = {{Thater}, Sabine and {Chaturvedi}, Avinash and {Krajnovi{\'c}}, Davor and {Cappellari}, Michele and {Khochfar}, Sadegh and {Naab}, Thorsten and {Sarzi}, Marc and {van de Ven}, Glenn},
        title = "{Supermassive black holes in six triaxial galaxies: Insights from SINFONI and MUSE observations}",
      journal = {\aap},
         year = 2026,
        month = aug,
       volume = {712},
        pages = {A105},
          doi = {10.1051/0004-6361/202557888},
archivePrefix = {arXiv},
       eprint = {2605.28959}
}

@ARTICLE{Thomas&Lipka2022,
       author = {{Thomas}, Jens and {Lipka}, Mathias},
        title = "{A simple data-driven method to optimize the penalty strengths of penalized models and its application to non-parametric smoothing}",
      journal = {\mnras},
         year = 2022,
        month = jun,
       volume = {514},
       number = {4},
        pages = {6203-6214},
          doi = {10.1093/mnras/stac1581}
}

@ARTICLE{Thomas2004,
       author = {{Thomas}, J. and {Saglia}, R. P. and {Bender}, R. and {Thomas}, D. and {Gebhardt}, K. and {Magorrian}, J. and {Richstone}, D.},
        title = "{Mapping stationary axisymmetric phase-space distribution functions by orbit libraries}",
      journal = {\mnras},
         year = 2004,
        month = sep,
       volume = {353},
       number = {2},
        pages = {391-404},
          doi = {10.1111/j.1365-2966.2004.08072.x}
}

@ARTICLE{Magorrian2006,
       author = {{Magorrian}, John},
        title = "{Constraining black hole masses from stellar kinematics by summing over all possible distribution functions}",
      journal = {\mnras},
         year = 2006,
        month = dec,
       volume = {373},
       number = {1},
        pages = {425-434},
          doi = {10.1111/j.1365-2966.2006.11054.x},
archivePrefix = {arXiv},
       eprint = {astro-ph/0609238}
}

@ARTICLE{Houghton2006,
       author = {{Houghton}, R.~C.~W. and {Magorrian}, J. and {Sarzi}, M. and {Thatte}, N. and {Davies}, R.~L. and {Krajnovi{\'c}}, D.},
        title = "{The central kinematics of NGC 1399 measured with 14 pc resolution}",
      journal = {\mnras},
         year = 2006,
        month = mar,
       volume = {367},
       number = {1},
        pages = {2-18},
          doi = {10.1111/j.1365-2966.2005.09713.x},
archivePrefix = {arXiv},
       eprint = {astro-ph/0510278}
}

@ARTICLE{Waters2024,
       author = {{Waters}, Thomas K. and {G{\"u}ltekin}, Kayhan and {Gebhardt}, Karl and {Nagar}, Neil and {{\'A}vila}, Vanessa},
        title = "{A Stellar Dynamical Mass Measurement of the Supermassive Black Hole in NGC 3258}",
      journal = {\apj},
         year = 2024,
        month = aug,
       volume = {971},
       number = {2},
        pages = {149},
          doi = {10.3847/1538-4357/ad5a91},
archivePrefix = {arXiv},
       eprint = {2406.14623}
}

@ARTICLE{Waters2026,
       author = {{Waters}, Thomas K. and {G{\"u}ltekin}, Kayhan and {Gebhardt}, Karl and {Foskic}, Soch and {Kadri}, Ahmad},
        title = "{A Supermassive Black Hole Mass Measurement in NGC 5102 with Schwarzschild Orbit-superposition Modeling}",
      journal = {\apj},
         year = 2026,
        month = aug,
       volume = {1007},
       number = {1},
        pages = {63},
          doi = {10.3847/1538-4357/ae8793},
archivePrefix = {arXiv},
       eprint = {2607.26186}
}

@ARTICLE{Zhang2026,
       author = {{Zhang}, HanYuan and {Chemaly}, David and {Vasiliev}, Eugene and {Belokurov}, Vasily and {Evans}, N. Wyn and {Shen}, Juntai},
        title = "{SchwarMAX: a GPU-friendly Schwarzschild orbit-superposition modelling framework}",
      journal = {arXiv e-prints},
         year = 2026,
        month = jul,
          eid = {arXiv:2607.00117},
        pages = {arXiv:2607.00117},
archivePrefix = {arXiv},
       eprint = {2607.00117},
 primaryClass = {astro-ph.GA}
}

@ARTICLE{numpy2020,
       author = {{Harris}, Charles R. and {Millman}, K. Jarrod and {van der Walt}, St{\'e}fan J. and {Gommers}, Ralf and {Virtanen}, Pauli and {Cournapeau}, David and {Wieser}, Eric and {Taylor}, Julian and {Berg}, Sebastian and {Smith}, Nathaniel J. and {Kern}, Robert and {Picus}, Matti and {Hoyer}, Stephan and {van Kerkwijk}, Marten H. and {Brett}, Matthew and {Haldane}, Allan and {del R{\'\i}o}, Jaime Fern{\'a}ndez and {Wiebe}, Mark and {Peterson}, Pearu and {G{\'e}rard-Marchant}, Pierre and {Sheppard}, Kevin and {Reddy}, Tyler and {Weckesser}, Warren and {Abbasi}, Hameer and {Gohlke}, Christoph and {Oliphant}, Travis E.},
        title = "{Array programming with NumPy}",
      journal = {\nat},
         year = 2020,
        month = sep,
       volume = {585},
       number = {7825},
        pages = {357-362},
          doi = {10.1038/s41586-020-2649-2}
}

@ARTICLE{scipy2020,
       author = {{Virtanen}, Pauli and {Gommers}, Ralf and {Oliphant}, Travis E. and {Haberland}, Matt and {Reddy}, Tyler and {Cournapeau}, David and {Burovski}, Evgeni and {Peterson}, Pearu and {Weckesser}, Warren and {Bright}, Jonathan and {van der Walt}, St{\'e}fan J. and {Brett}, Matthew and {Wilson}, Joshua and {Millman}, K. Jarrod and {Mayorov}, Nikolay and {Nelson}, Andrew R.~J. and {Jones}, Eric and {Kern}, Robert and {Larson}, Eric and {Carey}, C.~J. and {Polat}, {\.I}lhan and {Feng}, Yu and {Moore}, Eric W. and {VanderPlas}, Jake and {Laxalde}, Denis and {Perktold}, Josef and {Cimrman}, Robert and {Henriksen}, Ian and {Quintero}, E.~A. and {Harris}, Charles R. and {Archibald}, Anne M. and {Ribeiro}, Ant{\^o}nio H. and {Pedregosa}, Fabian and {van Mulbregt}, Paul and {SciPy 1.0 Contributors}},
        title = "{SciPy 1.0: fundamental algorithms for scientific computing in Python}",
      journal = {Nature Methods},
         year = 2020,
        month = feb,
       volume = {17},
        pages = {261-272},
          doi = {10.1038/s41592-019-0686-2}
}

@ARTICLE{sklearn2011,
       author = {{Pedregosa}, F. and {Varoquaux}, G. and {Gramfort}, A. and {Michel}, V. and {Thirion}, B. and {Grisel}, O. and {Blondel}, M. and {Prettenhofer}, P. and {Weiss}, R. and {Dubourg}, V. and {Vanderplas}, J. and {Passos}, A. and {Cournapeau}, D. and {Brucher}, M. and {Perrot}, M. and {Duchesnay}, E.},
        title = "{Scikit-learn: Machine Learning in Python}",
      journal = {Journal of Machine Learning Research},
         year = 2011,
       volume = {12},
        pages = {2825-2830}
}

@ARTICLE{Kushner1964,
       author = {{Kushner}, Harold J.},
        title = "{A New Method of Locating the Maximum Point of an Arbitrary Multipeak Curve in the Presence of Noise}",
      journal = {Journal of Basic Engineering},
         year = 1964,
       volume = {86},
       number = {1},
        pages = {97-106},
          doi = {10.1115/1.3653121}
}

@BOOK{Niederreiter1992,
       author = {{Niederreiter}, Harald},
        title = "{Random Number Generation and Quasi-Monte Carlo Methods}",
    publisher = {Society for Industrial and Applied Mathematics},
       series = {CBMS-NSF Regional Conference Series in Applied Mathematics},
       volume = {63},
         year = 1992,
      address = {Philadelphia},
          doi = {10.1137/1.9781611970081}
}

@INCOLLECTION{Owen1995,
       author = {{Owen}, Art B.},
        title = "{Randomly Permuted (t,m,s)-Nets and (t,s)-Sequences}",
    booktitle = {Monte Carlo and Quasi-Monte Carlo Methods in Scientific Computing},
       editor = {{Niederreiter}, Harald and {Shiue}, Peter Jau-Shyong},
       series = {Lecture Notes in Statistics},
       volume = {106},
    publisher = {Springer},
      address = {New York},
         year = 1995,
        pages = {299-317},
          doi = {10.1007/978-1-4612-2552-2_19}
}

@INCOLLECTION{Ginsbourger2010,
       author = {{Ginsbourger}, David and {Le Riche}, Rodolphe and {Carraro}, Laurent},
        title = "{Kriging Is Well-Suited to Parallelize Optimization}",
    booktitle = {Computational Intelligence in Expensive Optimization Problems},
       editor = {{Tenne}, Yoel and {Goh}, Chi-Keong},
       series = {Adaptation, Learning, and Optimization},
       volume = {2},
    publisher = {Springer},
      address = {Berlin, Heidelberg},
         year = 2010,
        pages = {131-162},
          doi = {10.1007/978-3-642-10701-6_6}
}

@ARTICLE{Picheny2013,
       author = {{Picheny}, Victor and {Wagner}, Tobias and {Ginsbourger}, David},
        title = "{A Benchmark of Kriging-Based Infill Criteria for Noisy Optimization}",
      journal = {Structural and Multidisciplinary Optimization},
         year = 2013,
       volume = {48},
       number = {3},
        pages = {607-626},
          doi = {10.1007/s00158-013-0919-4}
}

@INPROCEEDINGS{Gelbart2014,
       author = {{Gelbart}, Michael A. and {Snoek}, Jasper and {Adams}, Ryan P.},
        title = "{Bayesian Optimization with Unknown Constraints}",
    booktitle = {Proceedings of the Thirtieth Conference on Uncertainty in Artificial Intelligence},
         year = 2014,
        pages = {250-259},
    publisher = {AUAI Press},
      address = {Arlington, VA}
}

@ARTICLE{Shahriari2016,
       author = {{Shahriari}, Bobak and {Swersky}, Kevin and {Wang}, Ziyu and {Adams}, Ryan P. and {de Freitas}, Nando},
        title = "{Taking the Human Out of the Loop: A Review of Bayesian Optimization}",
      journal = {Proceedings of the IEEE},
         year = 2016,
       volume = {104},
       number = {1},
        pages = {148-175},
          doi = {10.1109/JPROC.2015.2494218}
}

@ARTICLE{Matousek1998,
       author = {{Matou{\v{s}}ek}, Ji{\v{r}}{\'\i}},
        title = "{On the L2-Discrepancy for Anchored Boxes}",
      journal = {Journal of Complexity},
         year = 1998,
       volume = {14},
       number = {4},
        pages = {527-556},
          doi = {10.1006/jcom.1998.0489}
}

@ARTICLE{Hunter2007,
       author = {{Hunter}, John D.},
        title = "{Matplotlib: A 2D Graphics Environment}",
      journal = {Computing in Science and Engineering},
         year = 2007,
       volume = {9},
       number = {3},
        pages = {90-95},
          doi = {10.1109/MCSE.2007.55}
}

@INPROCEEDINGS{McKinney2010,
       author = {{McKinney}, Wes},
        title = "{Data Structures for Statistical Computing in Python}",
    booktitle = {Proceedings of the 9th Python in Science Conference},
       editor = {{van der Walt}, St{\'e}fan and {Millman}, Jarrod},
         year = 2010,
        pages = {56-61},
          doi = {10.25080/Majora-92bf1922-00a}
}

@MISC{pandas_zenodo,
       author = {{The pandas development team}},
        title = "{pandas-dev/pandas: Pandas}",
    publisher = {Zenodo},
         year = 2020,
          doi = {10.5281/zenodo.3509134}
}

@BOOK{Binney&Tremaine2008,
       author = {{Binney}, James and {Tremaine}, Scott},
        title = "{Galactic Dynamics: Second Edition}",
    publisher = {Princeton University Press},
      address = {Princeton, NJ},
         year = 2008,
       adsurl = {https://ui.adsabs.harvard.edu/abs/2008gady.book.....B},
}

@MISC{sagari,
       author = {{Waters}, Thomas K. and {G{\"u}ltekin}, Kayhan},
        title = "{SAGARI: Schwarzschild Adaptive Gaussian-process Acquisition, Refinement, and Inference}",
    publisher = {Zenodo},
         year = 2026,
          doi = {10.5281/zenodo.23386326}
}

@ARTICLE{Gultekin2009a,
       author = {{G{\"u}ltekin}, Kayhan and {Richstone}, Douglas O. and {Gebhardt}, Karl and {Lauer}, Tod R. and {Pinkney}, Jason and {Aller}, M.~C. and {Bender}, Ralf and {Dressler}, Alan and {Faber}, S.~M. and {Filippenko}, Alexei V. and {Green}, Richard and {Ho}, Luis C. and {Kormendy}, John and {Siopis}, Christos},
        title = "{A Quintet of Black Hole Mass Determinations}",
      journal = {\apj},
         year = 2009,
        month = apr,
       volume = {695},
       number = {2},
        pages = {1577-1590},
          doi = {10.1088/0004-637X/695/2/1577},
archivePrefix = {arXiv},
       eprint = {0901.4162}
}

@ARTICLE{Neureiter2023,
       author = {{Neureiter}, B. and {de Nicola}, S. and {Thomas}, J. and {Saglia}, R. and {Bender}, R. and {Rantala}, A.},
        title = "{Accuracy and precision of triaxial orbit models I: SMBH mass, stellar mass and dark-matter halo}",
      journal = {\mnras},
         year = 2023,
       volume = {519},
       number = {2},
        pages = {2004-2016},
          doi = {10.1093/mnras/stac3652}
}

@ARTICLE{Huang2006,
       author = {{Huang}, D. and {Allen}, T.~T. and {Notz}, W.~I. and {Zeng}, N.},
        title = "{Global Optimization of Stochastic Black-Box Systems via Sequential Kriging Meta-Models}",
      journal = {Journal of Global Optimization},
         year = 2006,
       volume = {34},
       number = {3},
        pages = {441-466},
          doi = {10.1007/s10898-005-2454-3}
}

@ARTICLE{Tong2006,
       author = {{Tong}, Charles},
        title = "{Refinement strategies for stratified sampling methods}",
      journal = {Reliability Engineering \& System Safety},
         year = 2006,
        month = oct,
       volume = {91},
       number = {10-11},
        pages = {1257-1265},
          doi = {10.1016/j.ress.2005.11.027}
}

@ARTICLE{Sallaberry2008,
       author = {{Sallaberry}, C.~J. and {Helton}, J.~C. and {Hora}, S.~C.},
        title = "{Extension of Latin hypercube samples with correlated variables}",
      journal = {Reliability Engineering \& System Safety},
         year = 2008,
        month = jul,
       volume = {93},
       number = {7},
        pages = {1047-1059},
          doi = {10.1016/j.ress.2007.04.005}
}

@ARTICLE{Syer&Tremaine1996,
       author = {{Syer}, D. and {Tremaine}, S.},
        title = "{Made-to-measure N-body systems}",
      journal = {\mnras},
         year = 1996,
        month = sep,
       volume = {282},
       number = {1},
        pages = {223-233},
          doi = {10.1093/mnras/282.1.223}
}

@INPROCEEDINGS{Goldberg1998,
       author = {{Goldberg}, P.~W. and {Williams}, C.~K.~I. and {Bishop}, C.~M.},
        title = "{Regression with Input-dependent Noise: A Gaussian Process Treatment}",
    booktitle = {Advances in Neural Information Processing Systems 10},
       editor = {{Jordan}, M.~I. and {Kearns}, M.~J. and {Solla}, S.~A.},
    publisher = {MIT Press},
      address = {Cambridge, MA},
         year = 1998,
        pages = {493-499}
}

@INPROCEEDINGS{Snoek2012,
       author = {{Snoek}, Jasper and {Larochelle}, Hugo and {Adams}, Ryan P.},
        title = "{Practical Bayesian Optimization of Machine Learning Algorithms}",
    booktitle = {Advances in Neural Information Processing Systems 25},
         year = 2012,
        pages = {2951-2959},
    publisher = {Curran Associates, Inc.},
      address = {Red Hook, NY},
archivePrefix = {arXiv},
       eprint = {1206.2944}
}

@ARTICLE{Gramacy&Lee2012,
       author = {{Gramacy}, Robert B. and {Lee}, Herbert K.~H.},
        title = "{Cases for the nugget in modeling computer experiments}",
      journal = {Statistics and Computing},
         year = 2012,
       volume = {22},
       number = {3},
        pages = {713-722},
          doi = {10.1007/s11222-010-9224-x}
}

@ARTICLE{WatersGultekin2027,
  author = {{Waters}, Thomas K. and {G{\"u}ltekin}, Kayhan},
  title = {The First Stellar-dynamical Black Hole Mass Measurement in M86 (NGC~4406)},
  journal = {in preparation},
  year = {2027},
  note = {PROVISIONAL KEY and TITLE, update once finalized}
}

@ARTICLE{Waters2027,
  author = {{Waters}, Thomas K. and {G{\"u}ltekin}, Kayhan and {Bloor}, Callum and {Nagar}, Neil and {Gebhardt}, Karl},
  title = {The Mass of the Supermassive Black Hole in NGC~4751 and the Role of the Stellar Light Model},
  journal = {in preparation},
  year = {2027},
  note = {PROVISIONAL KEY, update once assigned a final citation}
}

@ARTICLE{YantovskiBarth2026,
  author = {{Yantovski-Barth}, M.~J. and {Zhang}, Hengyue and {Smyth}, Nolan and {Amvrosiadis}, Aristeidis and {Bureau}, Martin and {Hezaveh}, Yashar and {Perreault-Levasseur}, Laurence},
  title = {When Precision Exceeds Fidelity: Systematic Error Quantification for Inference with Misspecified Simulators},
  journal = {arXiv e-prints},
  year = {2026},
  archivePrefix = {arXiv},
  eprint = {2611.33282},
  primaryClass = {astro-ph.IM},
  note = {Accepted to the Sim2Science workshop (ML with Imperfect Scientific Models), NeurIPS 2026}
}

\end{document}